\documentclass[aps,prx,twocolumn,superscriptaddress]{revtex4-2}
\setcitestyle{sort,compress=true}
\usepackage[T1]{fontenc}
\usepackage[dvipsnames]{xcolor}
\usepackage{graphicx}
\usepackage{dcolumn}
\usepackage{bm}
\usepackage{amsmath}
\usepackage{physics}
\usepackage{titletoc}
\usepackage{algorithm}
\usepackage{amssymb}
\usepackage[colorlinks = true,]{hyperref}
\usepackage{siunitx}
\usepackage{tikz}
\usepackage{mathrsfs}
\usepackage[normalem]{ulem}
\usepackage{soul}

\begin{document}

\title{Using Collective Emission for Squeezed Light Generation}

\author{Aanal Jayesh Shah}
\thanks{These authors contributed equally to this work.}
\affiliation{Department of Physics and Astronomy, Purdue University, West Lafayette, IN 47906, USA}

\author{Lijuan Dong}
\thanks{These authors contributed equally to this work.}
\affiliation{Physics Department, Sapienza University, P.le A. Moro 2, 00185 Rome, Italy}

\author{Peter Kirton}
\affiliation{Department of Physics and SUPA, University of Strathclyde, Glasgow, G4 0NG, United Kingdom}

\author{Simone Felicetti}
\affiliation{Institute for Complex Systems, National Research Council (ISC-CNR), Via dei Taurini 19, 00185 Rome, Italy}
\affiliation{Physics Department, Sapienza University, P.le A. Moro 2, 00185 Rome, Italy}

\author{Hadiseh Alaeian}
\email{halaeian@purdue.edu}
\affiliation{Elmore Family School of Electrical and Computer Engineering, Purdue University, West Lafayette, IN 47906, USA}
\affiliation{Department of Physics and Astronomy, Purdue University, West Lafayette, IN 47906, USA}

\date{\today}

\begin{abstract}
Collective emission from an ensemble of quantum emitters coupled to common radiation modes is a cornerstone of quantum optics, but studies have mainly focused on the matter state, while the quantum state of the light generated during collective emission has received far less attention. We determine when and how collective emission produces non-classical light for ensembles of emitters coupled to a lossy cavity through one- and two-photon couplings. A weak $U(1)$ symmetry of the dissipative dynamics forbids quadrature squeezing for every symmetric initial state, including conventional superradiance: squeezed light requires an ensemble prepared with finite collective coherence, and the light inherits this macroscopic coherence as its resource. The two interactions produce squeezed light through qualitatively different mechanisms: One-photon coupling transfers collective-spin fluctuations to the field and yields weak squeezing that the cavity loss rapidly degrades. Two-photon coupling converts the coherence directly into a parametric drive, i.e., the cavity acts as a transient parametric amplifier, and the resulting squeezing is substantially stronger, robust to cavity loss, and independent of system size. The initial coherence of the collective spin controls the squeezing continuously, and the coherent light–matter exchange enhances it beyond the steady-state parametric bound. These results recast collective emission into a mechanism for quantum resource generation, in which the macroscopic coherence of the ensemble replaces the nonlinear medium of a conventional squeezed-light source.
\end{abstract}

\maketitle

\section{Introduction}~\label{sec:intro}
Collective light--matter interactions are a cornerstone of quantum optics and a resource for quantum technologies. The cooperative enhancement of the coupling and the photon-mediated interactions among the emitters are routinely exploited in cavity quantum electrodynamics, most notably to generate spin squeezing~\cite{Kitagawa1993, Wineland1994, Ma2011, Pezze2018} of atomic ensembles~\cite{Leroux2010, SchleierSmith2010, Bohnet2014, Hosten2016, Cox2016}. Many-body quantum optics is currently attracting renewed experimental and theoretical interest, spanning free-space atomic ensembles~\cite{Ferioli21, Glicenstein22, Agarwal24, Ferioli25}, ordered atomic arrays~\cite{Masson2022, Kornovan2023}, waveguide-coupled ensembles~\cite{Schemmer2026, Capurso26}, and cavity systems~\cite{Stitely2023, Yan23}. Among the most studied phenomena is Dicke superradiance, where the emitters radiate through their collective dipole rather than independently, giving rise to an accelerated burst of emission~\cite{Dicke1954, Gross1982}. Most studies focus on the dynamics of the emitters, including spin relaxation and the correlations generated by collective dissipation~\cite{Lemberger2021, Robicheaux2021, Boneberg2022, Barberena24}, the separability of the ensemble-averaged state throughout the decay~\cite{Zhang2025, Rosario25}, and the role of the initial many-body state~\cite{Alabbar2026}.

Much less is known about the quantum state of the light emitted in collective spontaneous emission. Quantum emitters are usually considered for the generation~\cite{Heindel2023} or processing~\cite{GonzalezTudela2024} of few-photon states. However, they can also serve as a source of squeezed light~\cite{Walls1983, Loudon1987}, which is of high relevance for quantum-information applications such as precision sensing in gravitational-wave detectors~\cite{LIGO2011, Tse2019}. Early studies of the Jaynes--Cummings~\cite{Jaynes1963} and Tavis--Cummings~\cite{Tavis1968} models found quadrature squeezing generated by coherent light--matter exchange~\cite{Vogel1989, Cao1992a, Cao1992b, Hassan1993}, and collective coherence in atomic vapors was recently used to produce squeezed light~\cite{Wang2026}. Squeezed-light generation has also been predicted~\cite{Walls1981} and observed~\cite{Ourjoumtsev2011,Schulte2015} with single emitters.
Understanding and optimizing the mechanisms by which quantum emitters generate squeezed light therefore remains a question of both fundamental and applied relevance.

In this context, it is very natural to consider two-photon interactions, where light and matter are exclusively coupled via the exchange of photon pairs. The relevance for squeezing generation has been recognized in early studies on multi-photon Jaynes--Cummings models~\cite{Vogel1989, Cao1992b, Gerry1988, Mir1991, Mir1993, Algarni2025}. 
Coherent two-photon interactions can be directly implemented with superconducting circuits~\cite{Deppe2008, Felicetti2018a, Felicetti2018b, Goetz2018, Ann2022, Stolyarov2025}, quantum dots~\cite{Meguebel2025}, and nano-mechanical systems~\cite{Zhou2006, Wang2016, SanchezMunoz2018}. Furthermore, they can be engineered via drive-mediated interactions using trapped ions or cold atoms~\cite{Felicetti2015, Schneeweiss2018, Dareau2018, Casanova2018, Cheng2018, Puebla2019, Cong2020}. Their optical and many-body properties has been explored in the context of superradiant phase transitions~\cite{Garbe2017, Chen2018, Cui2019, Garbe2020, Cui2020, Li2022b, Shah2025,laha2026}, collective emission~\cite{Wang2020, Delmonte2021, Piccione2022}, waveguide QED~\cite{Alushi2023}, critical sensing~\cite{Mutter2023, Ying2025}, non-classical state generation~\cite{Meguebel2025, GonzalezGutierrez2019, Gautier2022, VillasBoas2019}, and photon blockade~\cite{Liao2013, Zou2020, Wang2021, Zhang2023, Li2024, Liu2024, Solak2025, Zhou2025, Dong2026}. Whether, and how efficiently, a collective two-photon interaction converts macroscopic atomic coherence into squeezed light remains an open problem.

Here we determine the quantum state of the light generated collectively by an ensemble coupled to a lossy cavity, comparing one- and two-photon Tavis--Cummings interactions. We first establish a no-go result: a weak $U(1)$-symmetry of the Liouvillian forbids quadrature squeezing for every symmetric initial state, including the fully inverted state of Dicke superradiance. Squeezed light thus requires an initial state with finite transverse collective coherence. Combining full quantum simulations with analytical results in the bad-cavity regime, we then show that the two interactions convert this coherence through distinct mechanisms. For the one-photon coupling, squeezing appears at second order in the coupling strength; it is linked to the generation of spin squeezing and is rapidly suppressed by cavity loss. On the contrary, the two-photon coupling 
directly converts atomic coherence into below-vacuum squeezing for the cavity field. During the emitter relaxation, the ensemble acts as a transient degenerate parametric amplifier, and squeezing appears at first order in the two-photon coupling strength. The squeezing generation process with two-photon coupling is therefore effective even in the bad-cavity limit, robust to loss, independent of the emitter number, and continuously tunable through the initial spin coherence. 

The paper is organized as follows. Section~\ref{sec:model} introduces the generalized Tavis--Cummings model, the squeezing measure, and the symmetry constraints on the emitted field. Section~\ref{sec:squeezing} analyzes the transient squeezing in the overdamped-cavity regime and identifies the two mechanisms. Section~\ref{sec:scaling} examines the dependence on cavity loss and emitter number, and the squeezing duration. Section~\ref{sec:initial} studies the role of the initial spin coherence and the regime of coherent light--matter exchange. Section~\ref{sec:conclusion} summarizes the results and puts forward several follow-up directions.

\begin{figure}[t]
\centering
\includegraphics[width=1\linewidth]{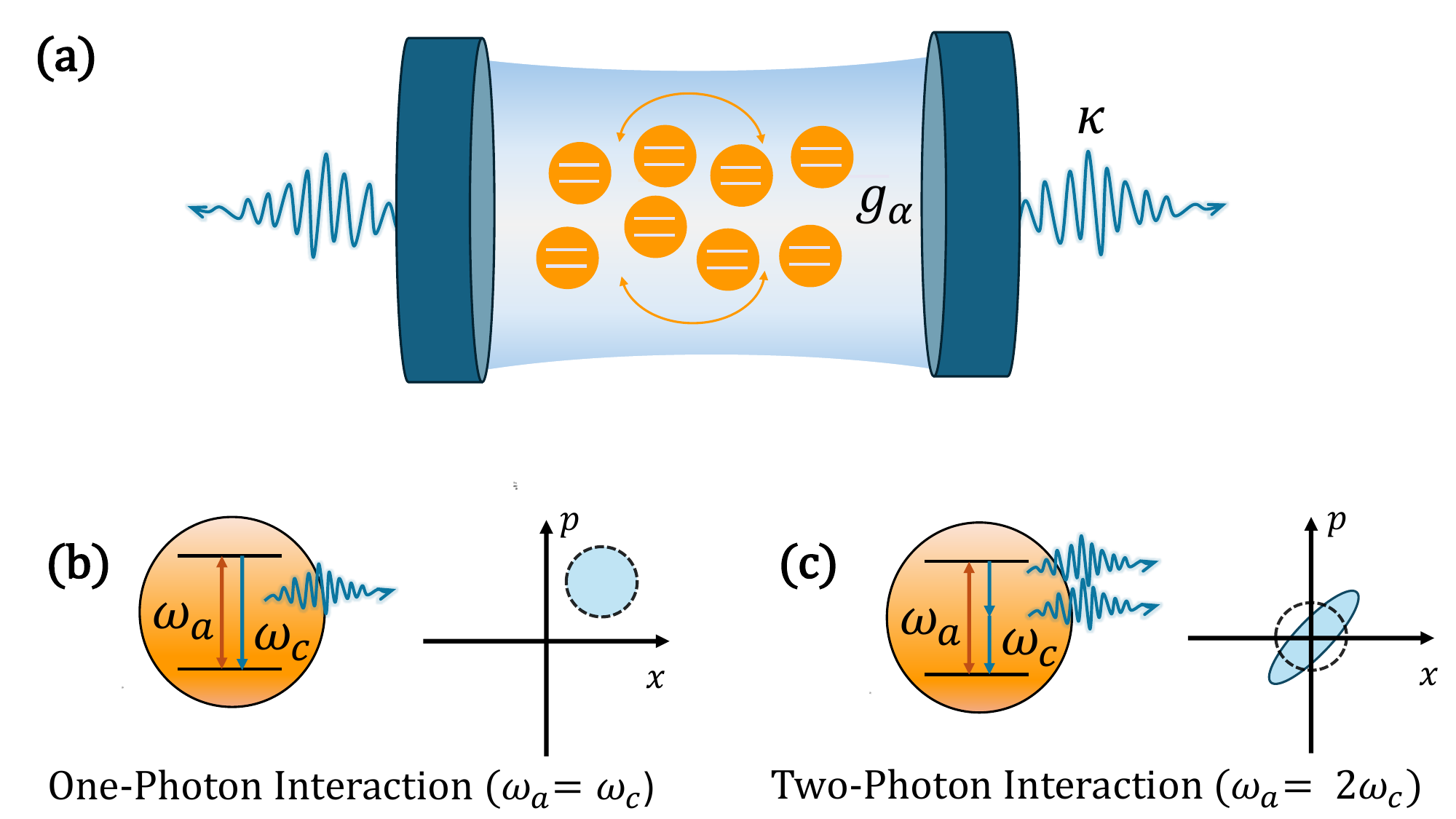}
\caption{\textbf{Schematics.} (a) An ensemble of $N$ identical two-level emitters coupled to a single-mode lossy cavity, with the photon loss rate $\kappa$. (b) and (c) The zoomed-in emitter emphasizes the one-photon resonance ($\omega_a = \omega_c$) with the two-photon processes ($\omega_a = 2\omega_c$), corresponding to $\alpha=1,2$ in Eq.~\eqref{eq:H}. The $px$ phase-space plots schematically depict the phase-space distributions of the cavity field in the overdamped regime: the one-photon coupling displaces the field and squeezes its fluctuations only weakly, whereas the two-photon coupling generates a strongly-squeezed state centered at the origin.}
\label{fig:schematic}
\end{figure}
 
\section{Model}~\label{sec:model}
We consider an ensemble of $N$ identical two-level emitters with transition frequency $\omega_a$, coupled to a single-mode lossy cavity of frequency $\omega_c$, as illustrated in Fig.~\ref{fig:schematic}(a). The one-photon (1-ph) and two-photon (2-ph) couplings are labeled by $\alpha=1,2$, respectively [Fig.~\ref{fig:schematic}(b),(c)]. Within the rotating-wave approximation, and in a frame rotating at $\omega_a/\alpha$ for the cavity and $\omega_a$ for the emitters, the unitary dynamics is governed by the generalized Tavis--Cummings (TC) Hamiltonian ($\hbar=1$)
\begin{equation}
    H_\alpha=\Delta_\alpha\, a^\dagger a+g_\alpha\left(a^\alpha J_+ + a^{\dagger\alpha}J_-\right),
    \qquad \alpha=1,2\,,
\label{eq:H}
\end{equation}
where $\Delta_\alpha=\omega_c-\omega_a/\alpha$ is the detuning of the cavity from the $\alpha$-photon resonance. 

The collective spin operators are
\begin{equation}
    J_\mu = \frac{1}{2}\sum_{i=1}^N \sigma_i^\mu,
    \qquad \mu=x,y,z\,,
\label{eq:Jmu}
\end{equation}
with $\sigma_i^\mu$ being the Pauli matrices of the $i$th emitter and $J_\pm=J_x\pm iJ_y$, satisfying $[J_x,J_y]=iJ_z$ and $[J_z,J_\pm]=\pm J_\pm$. 

To keep the collective interaction energy finite for any system size, and comparable for both interaction types, here we use a scaled coupling as
\begin{equation}
    g_\alpha \equiv \frac{g}{N^{\alpha/2}}\,,
\label{eq:scaling}
\end{equation}
with $g$ being the collective coupling strength.

The cavity is coupled to a Markovian environment through single-photon loss at rate $\kappa$, described by the jump operator $L=a$, and hence the density matrix evolves according to the following master equation
\begin{equation}
    \dot{\rho}= \mathcal{L}[\rho] = -i[H_\alpha,\rho]
    +\kappa\mathcal{D}[a]\rho\,,
\label{eq:ME}
\end{equation}
with the Lindblad dissipator as
\begin{equation}
    \mathcal{D}[L]\rho
    =L\rho L^\dagger
    -\frac{1}{2}\{L^\dagger L,\rho\}\,.
\label{eq:dissipator}
\end{equation}
The dynamics are controlled by the competition between the collective coupling and the cavity loss. For $\kappa\gg g$, often referred to as the \emph{bad-cavity regime}, the cavity is overdamped and adiabatically follows the slowly-evolving collective spin and hence can be eliminated. This yields a spin-only master equation (cf. the full derivation in Appendix~\ref{app:spinME} through a Schrieffer--Wolff elimination of the cavity field dynamics)
\begin{equation}
    \frac{d\rho_s}{dt}
    =-i[\chi_\alpha J_+J_-,\rho_s]
    +\Gamma_\alpha\mathcal{D}[J_-]\rho_s\,,
\label{eq:spinME}
\end{equation}
where dissipative and dispersive couplings are
\begin{equation}
    \Gamma_\alpha=\frac{4g_\alpha^2\kappa}{\kappa^2+4\Delta_\alpha^2},
    \qquad
    \chi_\alpha=-\frac{4g_\alpha^2\Delta_\alpha}{\kappa^2+4\Delta_\alpha^2}\,.
\label{eq:rates}
\end{equation}
As can be seen, both interactions produce similar collective decay channels at this order~\cite{Piccione2022}; the difference between the two models resides entirely in how the field is reconstructed from the spin, i.e., the subject of Sec.~\ref{sec:squeezing}. 

In the opposite limit, i.e., the coherent-exchange regime, often referred to as the \emph{good-cavity regime} $\kappa\lesssim g$, photons stay long enough to be coherently exchanged with the emitters, and emitter-photon correlations contribute to the field statistics, as will be discussed in Secs.~\ref{sec:scaling} and \ref{sec:initial}.

To characterize the quantum fluctuations of the field, we use the generalized field quadrature operator~\cite{Scully1997}
\begin{equation}
    X_\phi = \frac{1}{\sqrt{2}}\left(ae^{-i\phi} + a^\dagger e^{i\phi}\right),
\label{eq:quadrature}
\end{equation}
where $\phi$ is the quadrature orientation in the phase space. 

Further, we define the instantaneous minimum variance relative to the vacuum,
\begin{equation}
    V_{\min}(t) \equiv \min_{\phi}\left[\mathrm{Var}(X_\phi)\right]-\frac{1}{2}\,,
\label{eq:vmin}
\end{equation}
so that $V_{\min}(t)=0$ corresponds to the standard quantum limit (SQL), given by the quadrature variance of a vacuum or coherent state. Quadrature squeezing occurs whenever $V_{\min}(t)<0$. Besides, we also define a global minimum over the entire evolution as $V_{\min} \equiv \min_{t}[V_{\min}(t)]$. 

\subsection{No squeezing without spin coherence}~\label{sec:symmetry}
The variance of the generalized quadrature defined in Eq.~\eqref{eq:quadrature} is
\begin{equation}
    \mathrm{Var}(X_\phi) = \frac{1}{2} + \langle a^\dagger a\rangle
    - |\langle a\rangle|^2
    + \mathrm{Re}\left[e^{-2i\phi}\left(\langle a^2\rangle - \langle a\rangle^2\right)\right],
\label{eq:varX}
\end{equation}
which implies that non-vanishing field coherences are necessary for squeezing. 

The Hamiltonian in Eq.~\eqref{eq:H} conserves the excitation number $n_\mathrm{exc}=a^\dagger a + \alpha J_z$, and generates a continuous $U(1)$-symmetry with $U_\phi=\exp(i\phi\, n_\mathrm{exc})$. Moreover, the dissipator is invariant under this unitary transformation as $\mathcal{D}[e^{-i\phi}a]=\mathcal{D}[a]$. Thus, the Liouvillian also possesses a \emph{weak} $U(1)$-symmetry as $\mathcal{L}[U_\phi\rho U_\phi^\dagger] = U_\phi\mathcal{L}[\rho]U_\phi^\dagger$~\cite{Buca2012, Albert2014}. Therefore, for an initial state invariant under this symmetry, $U_\phi\rho(0)U_\phi^\dagger=\rho(0)$, the state remains invariant at all times. Since $\langle a^m\rangle$ acquires the phase $e^{-im\phi}$ under $U_\phi$, all field coherences vanish, $\langle a^m\rangle=0$ for $m \geq 1$ at all $t$, reducing Eq.~\eqref{eq:varX} to
\begin{equation}
    \mathrm{Var}(X_\phi)=\frac{1}{2}+\langle a^\dagger a\rangle\geq\frac{1}{2}
    \qquad \forall\,\phi,t\,.
\label{eq:nogo}
\end{equation}
Equation~\eqref{eq:nogo} establishes a simple no-go result: every $U(1)$-symmetric initial state, e.g., the cavity in vacuum combined with any $J_z$-diagonal spin state, including the fully inverted state of conventional superradiance, therefore produces a field at or above the SQL, independent of the interaction strength $g$ or order $\alpha$. Collective emission adds noise but no squeezing. Generating squeezed light therefore requires breaking the $U(1)$ symmetry, e.g., via an initial state that is not $U(1)$-invariant. Therefore, the conventional superradiance alone cannot generate quadrature squeezing. Squeezing can be achieved, for example, by initializing the spin ensemble with a finite transverse coherence, $\langle J_-\rangle \neq 0$.

\begin{figure}
\centering
\includegraphics[width=1\linewidth]{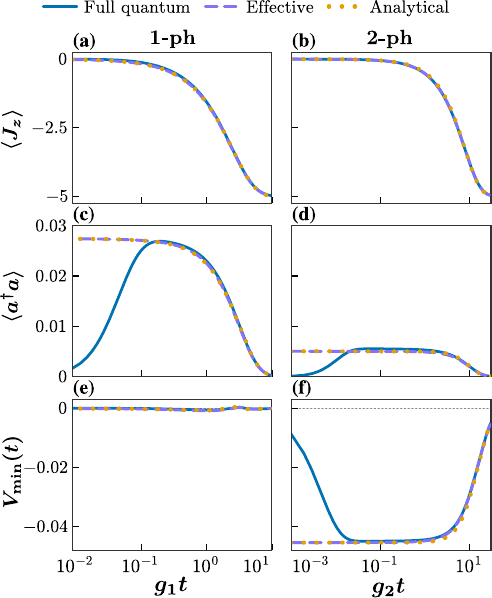}
\caption{\textbf{Spin and photon dynamics in the bad-cavity regime.}
Time evolution of the one-photon (left column) and two-photon (right column) Tavis--Cummings models. Panels (a) and (b) show the collective spin inversion $\langle J_z\rangle$. (c) and (d) show the intracavity photon number $\langle a^\dagger a\rangle$, and (e) and (f) show the minimum quadrature variance relative to the vacuum, $V_{\min}(t)$. Blue solid, purple dashed, and orange dotted curves show the full quantum, effective spin model, and the analytical results, respectively. The horizontal dotted lines in panels (e) and (f) mark the SQL. System parameters are $N=10$, $\kappa/g = 20$ and $\Delta_\alpha=0$, with the system initialized in the pure state given in Eq.~\eqref{eq:initial_state}.}
\label{fig:dynamics}
\end{figure}

\section{Transient field squeezing in the bad-cavity regime}~\label{sec:squeezing}
We first consider the overdamped regime, where the separation between the cavity and spin timescales makes the squeezing mechanisms explicit. 
We initialize the system in a pure product state, with the cavity in the vacuum and the emitters in a coherent spin state along $+x$,
\begin{equation}
    \rho(0)=\ketbra{\psi(0)}{\psi(0)}\,,
    \qquad
    \ket{\psi(0)}
    =\ket{0}_c\otimes\ket{+J_x}\,,
\label{eq:initial_state}
\end{equation}
where $\ket{0}_c$ denotes the cavity vacuum, $\langle +J_x\rangle=N/2$, $\langle J_z\rangle=0$, and $|\langle J_-\rangle|=N/2$. This is the maximum transverse coherence in an $N$-emitter ensemble, i.e., the maximally $U(1)$- symmetry-breaking coherent spin state preparation discussed in Sec.~\ref{sec:symmetry}.

For both $\alpha$-couplings, we compare the full quantum dynamics with semi-analytical and analytical approaches, as shown in Fig.~\ref{fig:dynamics}.
The effective model (dashed purple line) corresponds to the spin-only master equation in Eq.~\eqref{eq:spinME}, obtained under adiabatic elimination and solved numerically. The analytical results (dotted orange line) are obtained with adiabatic elimination and second-order cumulant expansion. Full quantum results are obtained by integrating Eq.~\eqref{eq:ME} numerically in the permutation-symmetric sector $J=N/2$~\cite{Lambert2026} with a truncated Fock space, verifying convergence with respect to the photon-number cutoff.

Figure~\ref{fig:dynamics} shows the resulting dynamics for both one- and two-photon coupling and for $g/\kappa=0.05$, deep in the bad-cavity regime. The spin inversion evolves from $\langle J_z\rangle=0$ toward negative values as excitations are emitted into the cavity and lost, subsequently [Figs.~\ref{fig:dynamics}(a),(b)], while the intra-cavity photon number develops a transient maximum [Figs.~\ref{fig:dynamics}(c),(d)]. The two models differ noticeably in the field quadrature variances. While the one-photon coupling produces only weak squeezing [Fig.~\ref{fig:dynamics}(e)], the two-photon coupling emission is accompanied by a pronounced variance reduction below the SQL, as shown in Fig.~\ref{fig:dynamics}(f). In both cases, the variance minimum occurs around the same time when the photon number is maximum, so the collective relaxation of the emitters and the generation of the non-classical field are concurrent. Aside from the initial transient dynamics, the effective spin-only model and the analytical expressions agree well with the true dynamics determined via the full-quantum model.

To better understand these results, we study the cavity Hamiltonian under the mean-field factorization of the spin--cavity correlations,
\begin{equation}
    H_{\mathrm{cav},\alpha}^{\mathrm{MF}}(t)
    =\Delta_\alpha\, a^\dagger a+ g_\alpha\left[
    \langle J_+(t)\rangle a^\alpha
    +\langle J_-(t)\rangle a^{\dagger\alpha}
    \right]\,.
\label{eq:parametric}
\end{equation}
For $\alpha=1$, the spin coherence acts as a classical drive, i.e., it displaces the initially empty cavity without affecting the fluctuations around the displaced amplitude. Squeezing therefore cannot appear at the level of first moments, and connected spin correlations must be retained. 

In contrast, for $\alpha=2$ the spin coherence acts as a parametric drive that generates $\langle a^2\rangle$ directly, so squeezing is captured by the spin--cavity factorization that retains the cavity second moments.

\emph{One-photon coupling.}--- On resonance, $\omega_a = \omega_c$, adiabatic elimination of the cavity at the level of second-order cumulants leads to the following analytical expression for the field fluctuations (cf. Appendix~\ref{app:one_photon} for the full derivation)
\begin{equation}
    V_{\min}^{(1)}(t)
    =\left(\frac{2g_1}{\kappa}\right)^2
    \left[
    \langle J_+J_-\rangle_c
    -\left|\langle J_-^2\rangle_c\right|
    \right]
    +\mathcal{O}(\kappa^{-4}),
\label{eq:vmin_1ph}
\end{equation}
where $\langle AB\rangle_c \equiv \langle AB\rangle-\langle A\rangle\langle B\rangle$ is the connected correlation. 

Both correlators vanish under the mean-field approximation: at this order, one-photon squeezing is carried entirely by spin fluctuations beyond mean field, with a transfer efficiency of $\left(\frac{2g_1}{\kappa}\right)^2$.

For the initial state on the equator of the Bloch sphere, as in Eq.~\eqref{eq:initial_state}, the two correlators in Eq.~\eqref{eq:vmin_1ph} are separately nonzero at $t=0$, $\langle J_+J_-\rangle_{c}=|\langle J_-^2\rangle_{c}|=N/4$, but cancel identically. The initial coherent spin state produces no squeezing at leading order, and all one-photon squeezing observed in Fig.~\ref{fig:dynamics}(e) is generated dynamically by the correlations that build up during the collective decay. This explains the discrepancies between the effective/analytical results and those from the full-quantum treatment. 

Equation~\eqref{eq:vmin_1ph} can be rewritten in terms of a spin-squeezing inequality, as shown in Appendix~\ref{appendix_spin_squeezing}. We can then conclude that, for one-photon coupling in the bad-cavity limit, field squeezing occurs if and only if the radiating collective dipole is itself squeezed. We show in the following how this fundamental limitation can be overcome with two-photon interactions.

\begin{figure}
\centering
\includegraphics[width=1\linewidth]{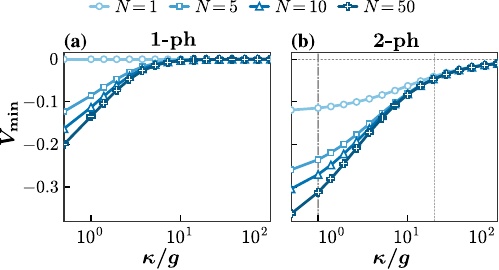}
\caption{\textbf{The role of system size and cavity decay on global minimum variance.} Global minimum quadrature variance $V_{\min}$ as a function of the normalized cavity decay rate $\kappa/g$ for the (a) one-photon and (b) two-photon Tavis--Cummings models, for $N=1$, $5$, $10$, and $50$, when the system is initiated at Eq.~\eqref{eq:initial_state}, and at resonance. The horizontal dashed lines in both panels delimit the SQL. In (b), the vertical dashed lines are the values of $\kappa/g$ considered for Fig. \ref{fig:Nscaling}, i.e., $\kappa/g = 1$ for the good-cavity regime and $\kappa/g = 20$ for the bad-cavity regime.}
\label{fig:kappa}
\end{figure}

\emph{Two-photon coupling.}--- The two-photon model has an additional discrete symmetry. The transformation $a \to -a$ leaves both $H_2$ in Eq.~\eqref{eq:H} and $\mathcal{D}[a]$ invariant, so the photon parity $\Pi=e^{i\pi a^\dagger a}$ generates an additional weak $\mathbb{Z}_2$ symmetry for the Liouvillian, independent of the spin state. This means, for any parity-symmetric initial \emph{field state}, such as the vacuum, all odd field moments vanish at all times, i.e., $\langle a^{2k+1}\rangle=0$. The field of the two-photon model is therefore always centered at the origin, $\langle a\rangle=0$, for every spin configuration, and its squeezing is carried entirely by $\langle a^\dagger a\rangle$ and $\langle a^2\rangle$ in Eq.~\eqref{eq:varX}.  This means that Eq.~\eqref{eq:vmin} reduces to $V_{\min}^{(2)}(t)=\langle a^\dagger a\rangle-|\langle a^2\rangle|$. On resonance, $\omega_a = 2\omega_c$, the spin--cavity factorization and adiabatic elimination of the cavity moments give (cf. Appendix~\ref{app:two_photon} for detailed information)
\begin{equation}
    V_{\min}^{(2)}(t)
    = -\frac{1}{2} \frac{\eta}{1 + \eta}\,, \quad \eta = \frac{4g_2}{\kappa} |\langle J_-\rangle|\,.
\label{eq:vmin_2ph}
\end{equation}
Equation~\eqref{eq:vmin_2ph} is the below-threshold variance of a degenerate parametric amplifier~\cite{Collett1984, Clerk2010} whose pump amplitude is given by the macroscopic spin coherence. The slaved cavity state is therefore a squeezed thermal state, as pictorially depicted in Fig.~\ref{fig:schematic}(c). 

Three features follow from Eq.~\eqref{eq:vmin_2ph}: (i) the leading squeezing contribution for this case is linear in $g_2/\kappa$ and depends only on the \emph{mean} transverse spin coherence, in contrast to the quadratic pre-factor in Eq.~\eqref{eq:vmin_1ph} for the one-photon result, (ii) the adiabatic description is a one-parameter law: all dependence on $N$, $\kappa$, and the initial orientation enters through an effective pump strength $\eta$, and (iii) $V_{\min}^{(2)}$ is a monotonic function of this effective pump, bounded by $-1/4$, set by the bad-cavity criterion, similar to the standard 3~dB squeezing of the steady-state limit of a below-threshold parametric amplifier~\cite{Collett1984}. 

The two mechanisms are summarized as follows: for $\alpha=1$, $\langle J_-\rangle$ sources only the field amplitude $\langle a\rangle$---a displacement---so any squeezing must come from connected fluctuations, entering at order $(g_1/\kappa)^2$ through Eq.~\eqref{eq:vmin_1ph}. For $\alpha=2$, $\langle J_-\rangle$ sources the quadratic moment $\langle a^2\rangle$ directly, and the finite mean coherence is sufficient to generate squeezing at order $g_2/\kappa$ through Eq.~\eqref{eq:vmin_2ph}. The one-photon interaction transfers the fluctuation state of the collective spin to the light; the two-photon interaction converts the coherence of the spins into a parametric gain, and hence the photons. This fundamental difference, rather than the magnitude of the coupling, is responsible for the contrast in Figs.~\ref{fig:dynamics}(e),(f) and underlies all of the scaling behavior examined below.

\section{Dependence on the cavity loss and the system size}
\label{sec:scaling}
In this section we quantify how different $\alpha$-couplings respond to cavity dissipation $\kappa$ and the number of emitters, $N$. 

\begin{figure}
\centering
\includegraphics[width=1\linewidth]{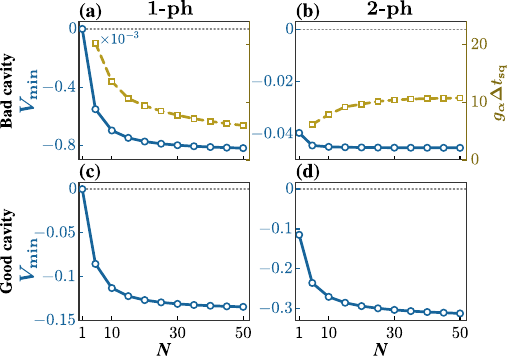}
\caption{\textbf{Minimum photon variance in good- and bad-cavity regimes.} Global minimum quadrature variance $V_{\min}$ (blue solid, left axes) and normalized squeezing duration $g_\alpha\Delta t_{\mathrm{sq}}$ [yellow dashed, right axes in (a),(b)] as functions of the emitter number $N$, for the one-photon (left column) and two-photon (right column) models with the initial state of Eq.~\eqref{eq:initial_state}. Panels (a),(b) correspond to the bad-cavity regime, $\kappa/g=20$; panels (c),(d) to the good-cavity regime, $\kappa/g=1$. The dashed horizontal line in each panel delimits the SQL.}
\label{fig:Nscaling}
\end{figure}

Figure~\ref{fig:kappa} shows the global minimum $V_{\min}$, optimized over quadrature angle and time, as a function of $\kappa/g$, for a few different system sizes. As shown in Fig.~\ref{fig:kappa}(a), for the one-photon
coupling, increasing the cavity decay rate suppresses
squeezing by slowing down the buildup of collective spin
correlations and reducing their transfer to the cavity
field, which scales as $(g/\kappa)^2$ as in Eq.~\eqref{eq:vmin_1ph}.

In contrast, the two-photon coupling case, depicted in Fig.~\ref{fig:kappa}(b), follows the scaling law of Eq.~\eqref{eq:vmin_2ph}: for the $+J_x$ spin state, the initial pump parameter is $2g/\kappa$, independent of $N$, so the minimum variance is the same for all $N$, as can be seen by the overlap of all curves for large $\kappa/g$ in Fig.~\ref{fig:kappa}(b). This minimum value is
\begin{equation}
    V_{\min}^{(2)}
    =-\frac{g}{\kappa+2g}\,,
\label{eq:universal_kappa}
\end{equation}
for all $N$, which approaches the parametric bound $-1/4$ as the threshold $\kappa/g=2$ is approached from above. Below $\kappa/g=2$, the initial coherence places the slaved cavity above threshold, and the transient must be computed from the full dynamics, the topic of Sec.~\ref{sec:initial}. The stark contrast between the one- and two-photon coupling is the central consequence of the mechanism identified in Sec.~\ref{sec:squeezing}: squeezing linear in $g/\kappa$ survives at dissipation levels where the fluctuation-mediated mechanism is negligible for the one-photon case.

Besides the reduced fluctuations, we characterize the time period $\Delta t_{\mathrm{sq}}$ over which the field remains non-classical 
\begin{equation}
    \Delta t_{\mathrm{sq}}
    \equiv \int_0^\infty dt\,
    \Theta\!\left[-V_{\min}(t)\right]\,,
    \label{eq:squeezing_duration}
\end{equation}
where $\Theta$ is the Heaviside step function with $\Theta(0)=0$. 

Figures~\ref{fig:Nscaling}(a),(b) show $V_{\min}$ (blue solid line) and $g_\alpha\Delta t_{\mathrm{sq}}$ (yellow dashed line) as functions of system size for one- and two-photon coupling, respectively. The two models separate exactly as the adiabatic theory predicts: the one-photon squeezing is weak, and the window over which the field stays below the SQL shrinks with increasing $N$ [cf. the yellow dashed line in Fig.~\ref{fig:Nscaling}(a)]. The attainable squeezing from the two-photon coupling, on the other hand, is set by $g/\kappa$ and hence is independent of the system size; notice the almost flat plateau of the blue line in Fig.~\ref{fig:Nscaling}(b). The normalized squeezing duration
$g_2\Delta t_{\mathrm{sq}}$ is approximately
$N$-independent as well. Under the collective scaling in Eq.~\eqref{eq:scaling} the mean-field spin dynamics written in the rescaled time $g_2 t$ is self-similar. Therefore, the equation of motion for $\langle J_z\rangle/N$ depends only on $\kappa/g$ (cf. Appendix~\ref{app:two_photon}). Both the depth and the duration of the two-photon squeezing window are thus intrinsic to the collective dynamics rather than system size.

To better understand the role of emitter-photon correlation, Figs.~\ref{fig:Nscaling}(c),(d) show the same quantities in the coherent-exchange or good-cavity limit. Here, the slaved-cavity description no longer applies, and the dynamics are transient oscillations with a self-depleting pump. Both models now develop squeezing that becomes stronger with $N$, with the enhancement considerably more pronounced for the two-photon coupling [Fig.~\ref{fig:Nscaling}(d)]. The qualitative change from bad-cavity results in Figs.~\ref{fig:Nscaling}(a),(b) is informative: in the bad-cavity limit the spin evolution reduces to collective decay, for which the ensemble-averaged spin state remains separable~\cite{Zhang2025} and the field inherits squeezing from connected---but not necessarily entangled---fluctuations; in the good-cavity regime, however, photons survive long enough for spin--cavity correlations to develop, and the growth of the squeezing with $N$ reflects this cooperative, exchange-mediated contribution.

It is worth mentioning that the one-photon results should not be read as a statement that squeezing vanishes in the thermodynamic limit. Equation~\eqref{eq:vmin_1ph} depends on connected spin fluctuations whose scaling with $N$ is itself determined by the many-body state dynamics. However, the one-photon squeezing remains fluctuation-driven for all $N$, whereas the two-photon interaction contains a coherent parametric contribution proportional to the mean transverse spin amplitude.

\section{Role of the initial spin coherence}
\label{sec:initial}
%
\begin{figure}
\centering
\includegraphics[width=1\linewidth]{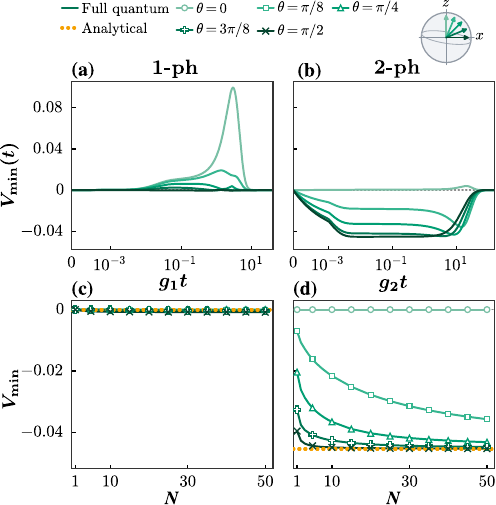}
\caption{\textbf{Initial spin coherence role in the bad-cavity regime.}
Left and right columns show the one- and two-photon Tavis--Cummings models, respectively. Panels (a),(b) show $V_{\min}(t)$ for $N=50$; panels (c),(d) show the global minimum $V_{\min}$ versus $N$. Green solid curves show full quantum results for initial coherent spin states in the $x$--$z$ plane with $\theta=0,\pi/8,\pi/4,3\pi/8,\pi/2$ from light to dark, as illustrated on the Bloch sphere above, when $\kappa/g=20, \Delta_\alpha=0$. The orange dotted lines denote the initial adiabatic
squeezing for $\theta=\pi/2$.}
\label{fig:theta_bad}
\end{figure}

The results above identify the transverse coherence as the resource that the emitter-photon interaction converts into cavity field squeezing. In this section, we study this further by changing the initial spin state. We consider a coherent spin state in the $x$--$z$ plane, parameterized by the polar angle $\theta$,
\begin{equation}
    \langle J_x(0)\rangle
    =
    \frac{N}{2}\sin\theta,
    \qquad
    \langle J_z(0)\rangle
    =
    \frac{N}{2}\cos\theta,
\label{eq:theta_state}
\end{equation}
with transverse spin coherence
\begin{equation}
    |\langle J_-(0)\rangle|
    =
    \frac{N}{2}\sin\theta\,.
\label{eq:Jminus_theta}
\end{equation}
The angle $\theta$ therefore controls the spin transverse component and hence the $U(1)$-symmetry breaking: $\theta=0$ is the fully symmetric, fully inverted state, while $\theta=\pi/2$ maximizes $|\langle J_-\rangle|$ at a fixed spin length, studied in the previous sections.

Figure~\ref{fig:theta_bad}(a),(b) show the full quantum dynamics in the bad-cavity regime ($g/\kappa = 0.05$), for different couplings. For $\theta=0$, the initial state is $U(1)$-symmetric, so $V_{\min}(t)=\langle a^\dagger a\rangle\geq0$ all the time, for both coupling orders and at any coupling strength.

The initial adiabatic two-photon squeezing increases
with the initial transverse polarization, as described
by Eq.~\eqref{eq:theta_2ph}, while the global minimum
also depends on the subsequent spin dynamics.
The one-photon model shows a weaker, indirect dependence on the state preparation, consistent with its fluctuation-mediated origin. There, the initial orientation matters only through the correlations the subsequent decay generates. The contrast between Eqs.~\eqref{eq:theta_2ph} and \eqref{eq:theta_1ph}---direct conversion of the mean coherence versus dynamical generation of connected fluctuations---is now attainable at the level of a single control parameter, $\theta$.

Evaluating Eq.~\eqref{eq:vmin_1ph} on the initial coherent state gives
\begin{equation}
    V_{\min}^{(1)}(t=0,\theta)
    =
    \frac{2g^2}{\kappa^2}
    \cos\theta(1+\cos\theta),
\label{eq:theta_1ph}
\end{equation}
which is $N$-independent. 

The $\theta$-tilted coherent spin state has an in-plane variance of $\mathcal{V}_{\min}^{\perp}=(N/4)\cos^2\theta$ against $\langle J_z\rangle=(N/2)\cos\theta$. In the upper hemisphere, the initial state therefore adds excess noise (notice the positive values in Fig.~\ref{fig:theta_bad}(a)); at $\theta=\pi/2$ the two contributions cancel exactly, and the squeezing observed later in the dynamics is entirely generated by the decay. 

For the two-photon model, evaluating Eq.~\eqref{eq:vmin_2ph} at the initial coherence gives, 
\begin{equation}
    V_{\min}^{(2)}(t=0,\theta)
    =
    -\frac{1}{2}\,
    \frac{\eta(\theta)}{1+\eta(\theta)},
    \qquad
    \eta(\theta)=\frac{2g\sin\theta}{\kappa},
\label{eq:theta_2ph}
\end{equation}
which is independent of $N$, as well.

Equation~\eqref{eq:theta_2ph} gives the initial squeezing, which for $0 \le \theta \le \pi/2$
does not correspond to the global minimum,
as the transverse coherence initially increases
during emission.
For $\theta=\pi/2$, however, the initial transverse
coherence is maximal, yielding the strongest
squeezing at $t=0$.
The analytical prediction in Fig.~\ref{fig:theta_bad}(d)
is therefore shown only for $\theta=\pi/2$.

\begin{figure}
\centering
\includegraphics[width=1\linewidth]{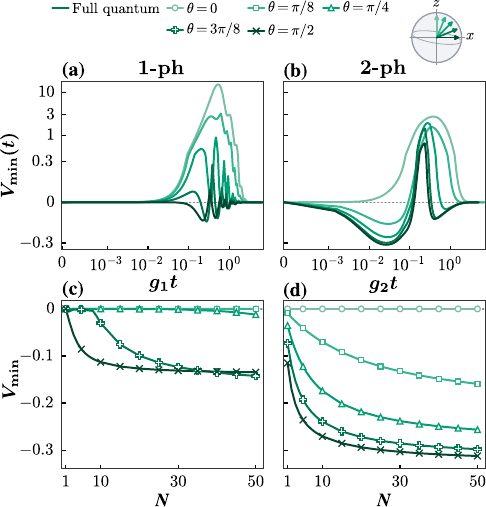}
\caption{\textbf{Initial spin coherence role in the good-cavity regime.}
Left and right columns show the one- and two-photon Tavis--Cummings models, respectively. Panels (a),(b) show $V_{\min}(t)$ for $N=50$, with a symmetric logarithmic $y$-axis (linear for $|V_{\min}(t)|\leq 0.35$); panels (c),(d) show the global minimum $V_{\min}$ versus $N$. Green solid curves show full quantum results for initial coherent spin states in the $x$--$z$ plane with $\theta=0,\pi/8,\pi/4,3\pi/8,\pi/2$ from light to dark, as illustrated on the Bloch sphere above, when $\kappa/g=1, \Delta_\alpha=0$.}
\label{fig:theta_good}
\end{figure}

Figure~\ref{fig:theta_good} shows the same study in the good-cavity regime ($g/\kappa = 1$), where the initial coherence places the state close to the parametric threshold and the cavity lifetime allows coherent spin-photon exchange. Two changes occur: (i) the one-photon model now develops appreciable squeezing, as shown for the temporal and global behaviors in Fig.~\ref{fig:theta_good}(a),(c): the longer photon lifetime lets the correlation-mediated mechanism act before the field is lost, confirming its dynamical character, and (ii) the two-photon squeezing increases beyond the adiabatic prediction of Eq.~\eqref{eq:theta_2ph}---the transient dynamics outperforms the quasi-static parametric response [Fig.~\ref{fig:theta_good}(b)], while remaining controlled by the initial coherence through $\theta$ as shown in Fig.~\ref{fig:theta_good}(d).

Together, Figs.~\ref{fig:theta_bad} and \ref{fig:theta_good} show that the overdamped limit is where the two mechanisms separate most cleanly, not where the two-photon advantage originates: increasing the cavity lifetime strengthens both mechanisms while preserving the direct control of the squeezing by the collective coherence.

\section{Conclusions}
\label{sec:conclusion}
Here, we have determined how collective emission maps the state of an ensemble of two-level emitters onto the quantum fluctuations of the intracavity field, for one- and two-photon Tavis--Cummings models in a lossy cavity. The weak $U(1)$-symmetry of the dissipative dynamics fixes the baseline: every symmetric preparation, including the fully inverted state of the conventional Dicke superradiance, generates a field whose quadrature noise is always at or above the SQL. Generating squeezed light from collective decay therefore requires symmetry-broken state preparations, and the transverse coherence $\langle J_-\rangle$ is the quantity that the field inherits.

The two coupling mechanisms convert this coherence through structurally different mechanisms. The one-photon coupling uses it only as a classical drive; squeezing is carried by connected spin fluctuations, entering at order $(g/\kappa)^2$, and reflects the squeezing of the radiating spins ---a mechanism that requires correlations, though not entanglement.

The two-photon coupling converts the mean spin coherence directly into the quadratic moment $\langle a^2\rangle$ generation: the cavity realizes a transient degenerate parametric amplifier whose variance follows the one-parameter law of Eq.~\eqref{eq:vmin_2ph}, with attainable squeezing at order $(g/\kappa)$. Rotating the initial spin confirms the role of spin coherence; two-photon squeezing tracks the available coherence $|\langle J_-\rangle|\propto\sin\theta$, while one-photon squeezing follows the correlations generated during the decay. 

In the good-cavity regime, when the cavity lifetime is extended, the coherent spin-photon exchange enhances both mechanisms, and the two-photon squeezing surpasses the bound set by the quasi-static response.

These results complement recent work that treats the light emitted in collective decay as a metrological resource. Superradiant decay of tilted collective-spin states has been proposed as a dissipative amplifier for spin readout~\cite{Koppenhofer2022, Koppenhofer2023}, and the information that the burst carries about the initial spin state has been quantified~\cite{Belliardo2026}. Those works ask how much information the emitted field contains; the present work characterizes the quantum state of the light, and shows that the same symmetry-broken preparations that encode a signal in the burst also determine whether the collective emission generates intracavity squeezing. The two perspectives together suggest collective emission as a source of both information and non-classicality, with the interaction order as the design parameter.

Several extensions follow directly. Higher interaction orders pump higher field cumulants---$\alpha=3$ sources $\langle a^3\rangle$---so that collective emission would generate non-Gaussian light already at the mean-field level. The intracavity analysis presented here can be extended to the output field through input--output theory~\cite{Collett1984, Gardiner1985}, for which the parametric structure of the two-photon model predicts spectral squeezing beyond the intracavity bound. On the implementation side, quadratic couplings of the required form are available in superconducting circuits~\cite{Felicetti2018a, Goetz2018, Ann2022, Stolyarov2025}, where the robustness of the two-photon mechanism to cavity loss identified here---squeezing of order $g_2/\kappa$ with no system-size penalty---is the operationally relevant figure of merit; the influence of emitter decay and dephasing on the two mechanisms remains to be quantified.

\begin{acknowledgments}
\noindent
HA acknowledges stimulating fruitful discussions with Klaus M\o lmer and Aashish Clerk.

Research was supported as part of QuPIDC, an Energy Frontier Research Center, funded by the US Department of Energy (DOE), Office of Science, Basic Energy Sciences (BES), under award number DE-SC0025620 (AJS and HA).
In addition, part of the research was supported by the US Department of Energy (DOE), the Office of Basic Energy Sciences (BES), and the Division of Materials Sciences and Engineering under award number DE-SC0025554 (AJS and HA). P.K.~acknowledges support from EPSRC (Grant Nos. EP/Z533713/1 and UKRI2897).

\end{acknowledgments}

\clearpage
\newpage
\bibliography{ref}

@misc{laha2026,
      title={Hamiltonian Stabilization of the Two-Photon Dicke Model}, 
      author={Pradip Laha and Kingshuk Adhikary and Subhashish Banerjee and Peter van Loock},
      year={2026},
      eprint={2611.26523},
      archivePrefix={arXiv},
      primaryClass={quant-ph},
      url={https://arxiv.org/abs/2611.26523}, 
}

@article{Heindel2023,
  title = {Quantum dots for photonic quantum information technology},
  author = {Heindel, Tobias and Kim, Je-Hyung and Gregersen, Niels and Rastelli, Armando and Reitzenstein, Stephan},
  journal = {Adv. Opt. Photon.},
  volume = {15},
  number = {3},
  pages = {613--738},
  year = {2023},
  doi = {10.1364/AOP.490091}
}

@article{GonzalezTudela2024,
  title = {Light--matter interactions in quantum nanophotonic devices},
  author = {Gonz{\'a}lez-Tudela, Alejandro and Reiserer, Andreas and Garc{\'\i}a-Ripoll, Juan Jos{\'e} and Garc{\'\i}a-Vidal, Francisco J.},
  journal = {Nat. Rev. Phys.},
  volume = {6},
  number = {3},
  pages = {166--179},
  year = {2024},
  doi = {10.1038/s42254-023-00681-1}
}

@article{Yan23,
  title = {Superradiant and Subradiant Cavity Scattering by Atom Arrays},
  author = {Yan, Zhenjie and Ho, Jacquelyn and Lu, Yue-Hui and Masson, Stuart J. and Asenjo-Garcia, Ana and Stamper-Kurn, Dan M.},
  journal = {Phys. Rev. Lett.},
  volume = {131},
  issue = {25},
  pages = {253603},
  numpages = {7},
  year = {2023},
  month = {Dec},
  publisher = {American Physical Society},
  doi = {10.1103/PhysRevLett.131.253603},
  url = {https://link.aps.org/doi/10.1103/PhysRevLett.131.253603}
}

@article{Ferioli21,
  title = {Storage and Release of Subradiant Excitations in a Dense Atomic Cloud},
  author = {Ferioli, Giovanni and Glicenstein, Antoine and Henriet, Loic and Ferrier-Barbut, Igor and Browaeys, Antoine},
  journal = {Phys. Rev. X},
  volume = {11},
  issue = {2},
  pages = {021031},
  numpages = {12},
  year = {2021},
  month = {May},
  publisher = {American Physical Society},
  doi = {10.1103/PhysRevX.11.021031},
  url = {https://link.aps.org/doi/10.1103/PhysRevX.11.021031}
}

@article{Agarwal24,
  title = {Directional Superradiance in a Driven Ultracold Atomic Gas in Free Space},
  author = {Agarwal, Sanaa and Chaparro, Edwin and Barberena, Diego and Orioli, A. Pi{\~n}eiro and Ferioli, G. and Pancaldi, S. and Ferrier-Barbut, I. and Browaeys, A. and Rey, A.M.},
  journal = {PRX Quantum},
  volume = {5},
  issue = {4},
  pages = {040335},
  numpages = {31},
  year = {2024},
  month = {Dec},
  publisher = {American Physical Society},
  doi = {10.1103/PRXQuantum.5.040335},
  url = {https://link.aps.org/doi/10.1103/PRXQuantum.5.040335}
}

@article{Glicenstein22,
author = {Antoine Glicenstein and Giovanni Ferioli and Antoine Browaeys and Igor Ferrier-Barbut},
journal = {Opt. Lett.},
number = {6},
pages = {1541--1544},
publisher = {Optica Publishing Group},
title = {From superradiance to subradiance: exploring the many-body Dicke ladder},
volume = {47},
month = {Mar},
year = {2022},
url = {https://opg.optica.org/ol/abstract.cfm?URI=ol-47-6-1541},
doi = {10.1364/OL.451903},
}

@article{Ferioli25,
  title = {Emergence of Second-Order Coherence in the Superradiant Emission from a Free-Space Atomic Ensemble},
  author = {Ferioli, Giovanni and Ferrier-Barbut, Igor and Browaeys, Antoine},
  journal = {Phys. Rev. Lett.},
  volume = {134},
  issue = {15},
  pages = {153602},
  numpages = {6},
  year = {2025},
  month = {Apr},
  publisher = {American Physical Society},
  doi = {10.1103/PhysRevLett.134.153602},
  url = {https://link.aps.org/doi/10.1103/PhysRevLett.134.153602}
}

@article{Capurso26,
  title={Superradiant decay in non-Markovian waveguide quantum electrodynamics},
  author={Capurso, Rosa Lucia and Calaj{\'o}, Giuseppe and Montangero, Simone and Pascazio, Saverio and Pepe, Francesco V and Maffei, Maria and Magnifico, Giuseppe and Facchi, Paolo},
  journal={Communications Physics},
  year={2026},
  publisher={Nature Publishing Group UK, London}
}

@article{Rosario25,
  title = {Unraveling Dicke Superradiant Decay with Separable Coherent Spin States},
  author = {Rosario, P. and Solak, L. O. R. and Cidrim, A. and Bachelard, R. and Schachenmayer, J.},
  journal = {Phys. Rev. Lett.},
  volume = {135},
  issue = {13},
  pages = {133602},
  numpages = {7},
  year = {2025},
  month = {Sep},
  publisher = {American Physical Society},
  doi = {10.1103/xcxr-sm9c},
  url = {https://link.aps.org/doi/10.1103/xcxr-sm9c}
}

@article{Barberena24,
  title = {Critical steady states of all-to-all squeezed and driven superradiance: An analytic approach},
  author = {Barberena, D. and Rey, Ana Maria},
  journal = {Phys. Rev. A},
  volume = {109},
  issue = {1},
  pages = {013709},
  numpages = {14},
  year = {2024},
  month = {Jan},
  publisher = {American Physical Society},
  doi = {10.1103/PhysRevA.109.013709},
  url = {https://link.aps.org/doi/10.1103/PhysRevA.109.013709}
}

@article{Alabbar2026,
  title = {Initiation of superradiance from different collective-spin states},
  author = {Alabbar, Adnan N. and Zhang, Zhenghao and Agarwal, Girish S.},
  journal = {Phys. Rev. A},
  publisher = {American Physical Society},
  volume = {114},
  issue = {3},
  pages = {033713},
  year = {2026},
  month = {Sep},
  doi = {10.1103/vrsw-rfwl}
}

@article{Algarni2025,
  title = {Squeezing-Induced Entanglement and Sub-Poissonian Statistics in an Extended {Jaynes--Cummings} Model with Pair Coherent Fields},
  author = {Algarni, Mariam and Berrada, Kamal and Abdel-Khalek, Sayed},
  journal = {Symmetry},
  volume = {17},
  pages = {1893},
  year = {2025},
  doi = {10.3390/sym17111893}
}

@article{Alushi2023,
  title = {Waveguide {QED} with Quadratic Light-Matter Interactions},
  author = {Alushi, Uesli and Ramos, Tom\'as and Garc\'{\i}a-Ripoll, Juan Jos\'e and Di Candia, Roberto and Felicetti, Simone},
  journal = {PRX Quantum},
  publisher = {American Physical Society},
  volume = {4},
  issue = {3},
  pages = {030326},
  year = {2023},
  month = {Aug},
  doi = {10.1103/prxquantum.4.030326}
}

@article{Ann2022,
  title = {Two-photon sideband interaction in a driven quantum {Rabi} model: Quantitative discussions with derived longitudinal drives and beyond the rotating wave approximation},
  author = {Ann, Byoung-moo and Kessels, Wouter and Steele, Gary A.},
  journal = {Phys. Rev. Res.},
  publisher = {American Physical Society},
  volume = {4},
  issue = {1},
  pages = {013005},
  year = {2022},
  month = {Jan},
  url = {https://link.aps.org/doi/10.1103/PhysRevResearch.4.013005}
}

@article{Bohnet2014,
  title = {Reduced Spin Measurement Back-Action for a Phase Sensitivity Ten Times Beyond the Standard Quantum Limit},
  author = {Bohnet, J. G. and Cox, K. C. and Norcia, M. A. and Weiner, J. M. and Chen, Z. and Thompson, J. K.},
  journal = {Nat. Photon.},
  volume = {8},
  pages = {731--736},
  year = {2014},
  doi = {10.1038/nphoton.2014.151}
}

@article{Boneberg2022,
  title = {Quantum fluctuations and correlations in open quantum {Dicke} models},
  author = {Boneberg, Mario and Lesanovsky, Igor and Carollo, Federico},
  journal = {Phys. Rev. A},
  publisher = {American Physical Society},
  volume = {106},
  issue = {1},
  pages = {012212},
  year = {2022},
  month = {Jul},
  doi = {10.1103/physreva.106.012212}
}

@article{Cao1992a,
  title = {Squeezing of Coherent Light by Repeated Interaction with Atoms},
  author = {Cao, Chang-qi and Ding, Xiao-hong},
  journal = {Phys. Rev. A},
  volume = {46},
  pages = {6042--6048},
  year = {1992},
  doi = {10.1103/physreva.46.6042}
}

@article{Cao1992b,
  title = {Effect of Detuning on Deep Squeezing of Coherent Light in the {Jaynes--Cummings} Model},
  author = {Cao, Chang-qi and Ding, Xiao-hong},
  journal = {Phys. Rev. A},
  volume = {46},
  pages = {6036--6041},
  year = {1992},
  doi = {10.1103/physreva.46.6036}
}

@article{Casanova2018,
  title = {Connecting nth order generalised quantum {Rabi} models: {Emergence} of nonlinear spin-boson coupling via spin rotations},
  author = {Casanova, Jorge and Puebla, Ricardo and Moya-Cessa, Hector and Plenio, Martin B.},
  journal = {npj Quantum Inf.},
  publisher = {Nature Publishing Group},
  volume = {4},
  number = {1},
  pages = {47},
  year = {2018},
  month = {sep},
  doi = {10.1038/s41534-018-0096-9}
}

@article{Chen2018,
  title = {Finite-size scaling analysis in the two-photon {Dicke} model},
  author = {Chen, Xiang-You and Zhang, Yu-Yu},
  journal = {Phys. Rev. A},
  publisher = {American Physical Society},
  volume = {97},
  issue = {5},
  number = {5},
  pages = {053821},
  year = {2018},
  month = {may},
  doi = {10.1103/physreva.97.053821}
}

@article{Cheng2018,
  title = {Nonlinear quantum {Rabi} model in trapped ions},
  author = {Cheng, Xiao-Hang and Arrazola, I{\~n}igo and Pedernales, Julen S. and Lamata, Lucas and Chen, Xi and Solano, Enrique},
  journal = {Phys. Rev. A},
  publisher = {American Physical Society},
  volume = {97},
  issue = {2},
  pages = {023624},
  year = {2018},
  month = {Feb},
  url = {https://link.aps.org/doi/10.1103/PhysRevA.97.023624}
}

@article{Clerk2010,
  title = {Introduction to quantum noise, measurement, and amplification},
  author = {Clerk, A. A. and Devoret, M. H. and Girvin, S. M. and Marquardt, Florian and Schoelkopf, R. J.},
  journal = {Rev. Mod. Phys.},
  publisher = {American Physical Society},
  volume = {82},
  issue = {2},
  pages = {1155--1208},
  year = {2010},
  month = {Apr},
  doi = {10.1103/revmodphys.82.1155}
}

@article{Collett1984,
  title = {Squeezing of intracavity and traveling-wave light fields produced in parametric amplification},
  author = {Collett, M. J. and Gardiner, C. W.},
  journal = {Phys. Rev. A},
  volume = {30},
  number = {3},
  pages = {1386--1391},
  year = {1984},
  doi = {10.1103/physreva.30.1386}
}

@article{Cong2020,
  title = {Selective interactions in the quantum {Rabi} model},
  author = {Cong, L. and Felicetti, S. and Casanova, J. and Lamata, L. and Solano, E. and Arrazola, I.},
  journal = {Phys. Rev. A},
  publisher = {American Physical Society},
  volume = {101},
  issue = {3},
  number = {3},
  pages = {032350},
  year = {2020},
  month = {mar},
  doi = {10.1103/physreva.101.032350}
}

@article{Cox2016,
  title = {Deterministic Squeezed States with Collective Measurements and Feedback},
  author = {Cox, Kevin C. and Greve, Graham P. and Weiner, Joshua M. and Thompson, James K.},
  journal = {Phys. Rev. Lett.},
  volume = {116},
  pages = {093602},
  year = {2016},
  doi = {10.1103/physrevlett.116.093602}
}

@article{Cui2019,
  title = {Two-photon {Rabi-Hubbard} and {Jaynes-Cummings-Hubbard} models: Photon-pair superradiance, {Mott} insulator, and normal phases},
  author = {Cui, Shifeng and H\'ebert, F. and Gr\'emaud, B. and Rousseau, V. G. and Guo, Wenan and Batrouni, G. G.},
  journal = {Phys. Rev. A},
  publisher = {American Physical Society},
  volume = {100},
  issue = {3},
  pages = {033608},
  year = {2019},
  month = {Sep},
  url = {https://link.aps.org/doi/10.1103/PhysRevA.100.033608}
}

@article{Cui2020,
  title = {Nonlinear two-photon {Rabi-Hubbard} model: Superradiance, photon, and photon-pair {Bose-Einstein} condensates},
  author = {Cui, Shifeng and Gr\'emaud, B. and Guo, Wenan and Batrouni, G. G.},
  journal = {Phys. Rev. A},
  publisher = {American Physical Society},
  volume = {102},
  issue = {3},
  pages = {033334},
  year = {2020},
  month = {Sep},
  url = {https://link.aps.org/doi/10.1103/PhysRevA.102.033334}
}

@article{Dareau2018,
  title = {Observation of {Ultrastrong} {Spin-Motion} {Coupling} for {Cold} {Atoms} in {Optical} {Microtraps}},
  author = {Dareau, A. and Meng, Y. and Schneeweiss, P. and Rauschenbeutel, A.},
  journal = {Phys. Rev. Lett.},
  publisher = {American Physical Society},
  volume = {121},
  issue = {25},
  pages = {253603},
  year = {2018},
  month = {Dec},
  url = {https://link.aps.org/doi/10.1103/PhysRevLett.121.253603}
}

@article{Delmonte2021,
  title = {Characterization of a {Two}-{Photon} {Quantum} {Battery}: {Initial} {Conditions}, {Stability} and {Work} {Extraction}},
  author = {Delmonte, Anna and Crescente, Alba and Carrega, Matteo and Ferraro, Dario and Sassetti, Maura},
  journal = {Entropy},
  volume = {23},
  number = {5},
  pages = {612},
  year = {2021},
  month = {may},
  doi = {10.3390/e23050612},
  article-number = {612},
  pubmedid = {34069301}
}

@article{Deppe2008,
  title = {Two-Photon Probe of the {Jaynes--Cummings} Model and Controlled Symmetry Breaking in Circuit {QED}},
  author = {Deppe, Frank and Mariantoni, Matteo and Menzel, E. P. and Marx, A. and Saito, S. and Kakuyanagi, K. and Tanaka, H. and Meno, T. and Semba, K. and Takayanagi, H. and Solano, E. and Gross, R.},
  journal = {Nat. Phys.},
  volume = {4},
  pages = {686--691},
  year = {2008},
  doi = {10.1038/nphys1016}
}

@article{Dicke1954,
  title = {Coherence in Spontaneous Radiation Processes},
  author = {Dicke, R. H.},
  journal = {Phys. Rev.},
  publisher = {American Physical Society},
  volume = {93},
  issue = {1},
  number = {1},
  pages = {99--110},
  year = {1954},
  month = {Jan},
  doi = {10.1103/physrev.93.99}
}

@article{Dong2026,
  title = {Collective Enhancement of Photon Blockade via Two-Photon Interactions},
  author = {Dong, Lijuan and Shah, Aanal Jayesh and Kirton, Peter and Alaeian, Hadiseh and Felicetti, Simone},
  journal = {PRX Quantum},
  publisher = {American Physical Society},
  volume = {7},
  issue = {2},
  pages = {020349},
  year = {2026},
  month = {Jun},
  doi = {10.1103/l477-z8jr}
}

@article{Felicetti2015,
  title = {Spectral collapse via two-phonon interactions in trapped ions},
  author = {Felicetti, S. and Pedernales, J. S. and Egusquiza, I. L. and Romero, G. and Lamata, L. and Braak, D. and Solano, E.},
  journal = {Phys. Rev. A},
  volume = {92},
  number = {3},
  pages = {033817},
  year = {2015},
  month = {sep},
  doi = {10.1103/physreva.92.033817}
}

@article{Felicetti2018a,
  title = {Two-photon quantum {Rabi} model with superconducting circuits},
  author = {Felicetti, S. and Rossatto, D. Z. and Rico, E. and Solano, E. and Forn-D\'{\i}az, P.},
  journal = {Phys. Rev. A},
  publisher = {American Physical Society},
  volume = {97},
  issue = {1},
  number = {1},
  pages = {013851},
  year = {2018},
  month = {Jan},
  doi = {10.1103/physreva.97.013851}
}

@article{Felicetti2018b,
  title = {Ultrastrong-coupling regime of nondipolar light-matter interactions},
  author = {Felicetti, Simone and Hwang, Myung-Joong and Le Boit\'e, Alexandre},
  journal = {Phys. Rev. A},
  publisher = {American Physical Society},
  volume = {98},
  issue = {5},
  pages = {053859},
  year = {2018},
  month = {Nov},
  doi = {10.1103/physreva.98.053859}
}

@article{FowlerWright2023,
  title = {Determining the validity of cumulant expansions for central spin models},
  author = {Fowler-Wright, Piper and Arnard\'ottir, Krist\'{\i}n B. and Kirton, Peter and Lovett, Brendon W. and Keeling, Jonathan},
  journal = {Phys. Rev. Res.},
  publisher = {American Physical Society},
  volume = {5},
  issue = {3},
  pages = {033148},
  year = {2023},
  month = {Sep},
  doi = {10.1103/physrevresearch.5.033148}
}

@article{Garbe2017,
  title = {Superradiant phase transition in the ultrastrong-coupling regime of the two-photon {Dicke} model},
  author = {Garbe, L. and Egusquiza, I. L. and Solano, E. and Ciuti, C. and Coudreau, T. and Milman, P. and Felicetti, S.},
  journal = {Phys. Rev. A},
  publisher = {American Physical Society},
  volume = {95},
  issue = {5},
  pages = {053854},
  year = {2017},
  month = {May},
  doi = {10.1103/physreva.95.053854}
}

@article{Garbe2020,
  title = {Dissipation-induced bistability in the two-photon {Dicke} model},
  author = {Garbe, Louis and Wade, Peregrine and Minganti, Fabrizio and Shammah, Nathan and Felicetti, Simone and Nori, Franco},
  journal = {Sci. Rep.},
  publisher = {Nature Publishing Group},
  volume = {10},
  issue = {1},
  number = {1},
  pages = {1--12},
  year = {2020},
  doi = {10.1038/s41598-020-69704-6}
}

@article{Gardiner1985,
  title = {Input and output in damped quantum systems: Quantum stochastic differential equations and the master equation},
  author = {Gardiner, C. W. and Collett, M. J.},
  journal = {Phys. Rev. A},
  volume = {31},
  number = {6},
  pages = {3761--3774},
  year = {1985},
  doi = {10.1103/physreva.31.3761}
}

@article{Gautier2022,
  title = {Combined {Dissipative} and {Hamiltonian} {Confinement} of {Cat} {Qubits}},
  author = {Gautier, Ronan and Sarlette, Alain and Mirrahimi, Mazyar},
  journal = {PRX Quantum},
  publisher = {American Physical Society},
  volume = {3},
  issue = {2},
  number = {2},
  pages = {020339},
  year = {2022},
  month = {may},
  doi = {10.1103/prxquantum.3.020339}
}

@article{Gerry1988,
  title = {Two-Photon {Jaynes--Cummings} Model Interacting with the Squeezed Vacuum},
  author = {Gerry, Christopher C.},
  journal = {Phys. Rev. A},
  volume = {37},
  pages = {2683--2686},
  year = {1988},
  doi = {10.1103/physreva.37.2683}
}

@article{Goetz2018,
  title = {{Parity-Engineered} {Light-Matter} {Interaction}},
  author = {Goetz, J. and Deppe, F. and Fedorov, K. G. and Eder, P. and Fischer, M. and Pogorzalek, S. and Xie, E. and Marx, A. and Gross, R.},
  journal = {Phys. Rev. Lett.},
  publisher = {American Physical Society},
  volume = {121},
  issue = {6},
  pages = {060503},
  year = {2018},
  month = {Aug},
  url = {https://link.aps.org/doi/10.1103/PhysRevLett.121.060503}
}

@article{GonzalezGutierrez2019,
  title = {Atomic {Bell} measurement via two-photon interactions},
  author = {Gonz\'alez-Guti\'errez, Carlos A. and Torres, Juan Mauricio},
  journal = {Phys. Rev. A},
  publisher = {American Physical Society},
  volume = {99},
  issue = {2},
  pages = {023854},
  year = {2019},
  month = {Feb},
  url = {https://link.aps.org/doi/10.1103/PhysRevA.99.023854}
}

@article{Gross1982,
  title = {Superradiance: An essay on the theory of collective spontaneous emission},
  author = {M. Gross and S. Haroche},
  journal = {Phys. Rep.},
  volume = {93},
  number = {5},
  pages = {301-396},
  year = {1982},
  doi = {10.1016/0370-1573(82)90102-8}
}

@article{Hassan1993,
  title = {Periodic Squeezing in the {Tavis--Cummings} Model},
  author = {Hassan, S. S. and Sebawe Abdalla, M. and Obada, A.-S. F. and Batarfi, H. A.},
  journal = {J. Mod. Opt.},
  volume = {40},
  number = {7},
  pages = {1351--1367},
  year = {1993},
  doi = {10.1080/09500349314551401}
}

@article{Hosten2016,
  title = {Measurement Noise 100 Times Lower than the Quantum-Projection Limit Using Entangled Atoms},
  author = {Hosten, Onur and Engelsen, Nils J. and Krishnakumar, Rajiv and Kasevich, Mark A.},
  journal = {Nature},
  volume = {529},
  pages = {505--508},
  year = {2016},
  doi = {10.1038/nature16176}
}

@article{Jaynes1963,
  title = {Comparison of Quantum and Semiclassical Radiation Theories with Application to the Beam {Maser}},
  author = {Jaynes, E. T. and Cummings, F. W.},
  journal = {Proc. IEEE},
  volume = {51},
  number = {1},
  pages = {89--109},
  year = {1963},
  doi = {10.1109/proc.1963.1664}
}

@article{Kira2008,
  title = {Cluster-expansion representation in quantum optics},
  author = {Kira, M. and Koch, S. W.},
  journal = {Phys. Rev. A},
  publisher = {American Physical Society},
  volume = {78},
  issue = {2},
  pages = {022102},
  year = {2008},
  month = {Aug},
  doi = {10.1103/physreva.78.022102}
}

@article{Kitagawa1993,
  title = {Squeezed spin states},
  author = {Kitagawa, M. and Ueda, M.},
  journal = {Phys. Rev. A},
  volume = {47},
  number = {6},
  pages = {5138--5143},
  year = {1993},
  doi = {10.1103/physreva.47.5138}
}

@misc{Kornovan2023,
  title = {Long persistent anticorrelations in few-qubit arrays},
  author = {Kornovan, Danil and Poddubny, Alexander and Poshakinsky, Alexander},
  publisher = {arXiv},
  year = {2023},
  month = {mar},
  doi = {10.48550/arxiv.2303.02085}
}

@article{Kubo1962,
  title = {Generalized Cumulant Expansion Method},
  author = {Kubo ,Ryogo},
  journal = {J. Phys. Soc. Jpn.},
  publisher = {},
  volume = {17},
  number = {7},
  pages = {1100-1120},
  year = {1962},
  month = {},
  doi = {10.1143/jpsj.17.1100}
}

@article{Lemberger2021,
  title = {Radiation eigenmodes of {Dicke} superradiance},
  author = {Lemberger, Benjamin and M{\o}lmer, Klaus},
  journal = {Phys. Rev. A},
  volume = {103},
  number = {3},
  pages = {033713},
  year = {2021},
  doi = {10.1103/physreva.103.033713}
}

@article{Leroux2010,
  title = {Implementation of Cavity Squeezing of a Collective Atomic Spin},
  author = {Leroux, Ian D. and Schleier-Smith, Monika H. and Vuleti{\'c}, Vladan},
  journal = {Phys. Rev. Lett.},
  volume = {104},
  pages = {073602},
  year = {2010},
  doi = {10.1103/physrevlett.104.073602}
}

@article{Li2022b,
  title = {Nonlinear dynamics of the dissipative anisotropic two-photon {Dicke} model},
  author = {Li, Jiahui and Fazio, Rosario and Chesi, Stefano},
  journal = {New J. Phys.},
  publisher = {IOP Publishing},
  volume = {24},
  issue = {24},
  number = {8},
  pages = {083039},
  year = {2022},
  month = {aug},
  doi = {10.1088/1367-2630/ac8897}
}

@article{Li2024,
  title = {Routes to chaos in the balanced two-photon {Dicke} model with qubit dissipation},
  author = {Li, Jiahui and Chesi, Stefano},
  journal = {Phys. Rev. A},
  volume = {109},
  number = {5},
  pages = {053702},
  year = {2024},
  month = {may},
  doi = {10.1103/physreva.109.053702}
}

@article{Liao2013,
  title = {Photon blockade in quadratically coupled optomechanical systems},
  author = {Liao, Jie-Qiao and Nori, Franco},
  journal = {Phys. Rev. A},
  publisher = {American Physical Society},
  volume = {88},
  issue = {2},
  pages = {023853},
  year = {2013},
  month = {Aug},
  doi = {10.1103/physreva.88.023853}
}

@article{LIGO2011,
  title = {A gravitational wave observatory operating beyond the quantum shot-noise limit},
  author = {{LIGO Scientific Collaboration}},
  journal = {Nat. Phys.},
  volume = {7},
  pages = {962--965},
  year = {2011},
  doi = {10.1038/nphys2083}
}

@article{Liu2024,
  title = {Unconventional photon blockade in the two-photon {Jaynes--Cummings} model with two-frequency cavity drivings and atom driving},
  author = {Liu, Xin and Tian, Meng-Yu and Cui, Xiao-Ning and Zhang, Xin-He},
  journal = {Chin. Phys. B},
  publisher = {Chinese Physical Society and IOP Publishing Ltd},
  volume = {33},
  number = {2},
  pages = {020308},
  year = {2024},
  month = {feb},
  doi = {10.1088/1674-1056/ad0cca}
}

@article{Loudon1987,
  title = {Squeezed Light},
  author = {Loudon, R. and Knight, P. L.},
  journal = {J. Mod. Opt.},
  volume = {34},
  pages = {709--759},
  year = {1987},
  doi = {10.1080/09500348714550721}
}

@article{Ma2011,
  title = {Quantum spin squeezing},
  author = {Ma, J. and Wang, X. and Sun, C. P. and Nori, F.},
  journal = {Phys. Rep.},
  volume = {509},
  number = {2-3},
  pages = {89--165},
  year = {2011},
  doi = {10.1016/j.physrep.2011.08.003}
}

@article{Masson2022,
  title = {Universality of {Dicke} superradiance in arrays of quantum emitters},
  author = {Masson, Stuart J. and Asenjo-Garcia, Ana},
  journal = {Nat. Commun.},
  volume = {13},
  year = {2022},
  doi = {10.1038/s41467-022-29805-4}
}

@misc{Meguebel2025,
  title = {Generation of frequency entanglement with an effective quantum dot-waveguide two-photon quadratic interaction},
  author = {Mohamed Meguebel and Maxime Federico and Simone Felicetti and Nadia Belabas and Nicolas Fabre},
  year = {2025},
  eprint = {2505.10121},
  archiveprefix = {arXiv},
  primaryclass = {quant-ph},
  url = {https://arxiv.org/abs/2505.10121}
}

@article{Mir1991,
  title = {Amplitude-Squared Squeezing in the Two-Photon {Jaynes--Cummings} Model},
  author = {Mir, Mubeen A. and Razmi, M. S. K.},
  journal = {Phys. Rev. A},
  volume = {44},
  pages = {6071},
  year = {1991},
  doi = {10.1103/physreva.44.6071}
}

@article{Mir1993,
  title = {Amplitude-Squared Squeezing in the Multiphoton {Jaynes--Cummings} Model: Effects of the Atomic Coherent States and Detuning},
  author = {Mir, Mubeen A.},
  journal = {Phys. Rev. A},
  volume = {47},
  pages = {4384},
  year = {1993},
  doi = {10.1103/physreva.47.4384}
}

@article{Mutter2023,
  title = {Transmission-based noise spectroscopy for quadratic qubit-resonator interactions},
  author = {Mutter, Philipp M. and Burkard, Guido},
  journal = {arXiv:2301.08551v1},
  year = {2023},
  month = {jan},
  url = {http://arxiv.org/abs/2301.08551}
}

@article{Ourjoumtsev2011,
  title = {Observation of Squeezed Light from One Atom Excited with Two Photons},
  author = {Ourjoumtsev, A. and Kubanek, A. and Koch, M. and Sames, C. and Pinkse, P. W. H. and Rempe, G. and Murr, K.},
  journal = {Nature},
  volume = {474},
  pages = {623--626},
  year = {2011},
  doi = {10.1038/nature10170}
}

@article{Pezze2018,
  title = {Quantum metrology with nonclassical states of atomic ensembles},
  author = {Pezz{\`e}, L. and Smerzi, A. and Oberthaler, M. K. and Schmied, R. and Treutlein, P.},
  journal = {Rev. Mod. Phys.},
  volume = {90},
  number = {3},
  pages = {035005},
  year = {2018},
  doi = {10.1103/revmodphys.90.035005}
}

@article{Piccione2022,
  title = {Two-photon-interaction effects in the bad-cavity limit},
  author = {Piccione, Nicol\`o and Felicetti, Simone and Bellomo, Bruno},
  journal = {Phys. Rev. A},
  publisher = {American Physical Society},
  volume = {105},
  issue = {1},
  pages = {L011702},
  year = {2022},
  month = {Jan},
  doi = {10.1103/physreva.105.l011702}
}

@article{Puebla2019,
  title = {Quantum simulation of multiphoton and nonlinear dissipative spin-boson models},
  author = {Puebla, R. and Casanova, J. and Houhou, O. and Solano, E. and Paternostro, M.},
  journal = {Phys. Rev. A},
  publisher = {American Physical Society},
  volume = {99},
  issue = {3},
  pages = {032303},
  year = {2019},
  month = {Mar},
  url = {https://link.aps.org/doi/10.1103/PhysRevA.99.032303}
}

@article{Robicheaux2021,
  title = {Beyond lowest order mean-field theory for light interacting with atom arrays},
  author = {Robicheaux, F. and Suresh, Deepak A.},
  journal = {Phys. Rev. A},
  publisher = {American Physical Society},
  volume = {104},
  issue = {2},
  pages = {023702},
  year = {2021},
  month = {Aug},
  doi = {10.1103/physreva.104.023702}
}

@article{SanchezBarquilla2020,
  title = {Cumulant expansion for the treatment of light--matter interactions in arbitrary material structures},
  author = {S{\'a}nchez-Barquilla, M and Silva, REF},
  journal = {J. Chem. Phys.},
  publisher = {AIP Publishing},
  volume = {152},
  number = {3},
  year = {2020}
}

@article{SanchezMunoz2018,
  title = {Hybrid {Systems} for the {Generation} of {Nonclassical} {Mechanical} {States} via {Quadratic} {Interactions}},
  author = {Sánchez Muñoz, Carlos and Lara, Antonio and Puebla, Jorge and Nori, Franco},
  journal = {Phys. Rev. Lett.},
  publisher = {American Physical Society},
  volume = {121},
  issue = {12},
  number = {12},
  pages = {123604},
  year = {2018},
  month = {sep},
  doi = {10.1103/physrevlett.121.123604}
}

@article{Schemmer2026,
  title = {Simple analytical model describing the collective nonlinear response of an ensemble of two-level emitters weakly coupled to a waveguide},
  author = {Schemmer, Max and Cordier, Martin and Pache, Lucas and Schneeweiss, Philipp and Volz, J{\"u}rgen and Rauschenbeutel, Arno},
  journal = {Phys. Rev. A},
  publisher = {American Physical Society},
  volume = {114},
  issue = {1},
  pages = {013711},
  year = {2026},
  month = {Jul},
  doi = {10.1103/svb4-98c2}
}

@article{SchleierSmith2010,
  title = {States of an Ensemble of Two-Level Atoms with Reduced Quantum Uncertainty},
  author = {Schleier-Smith, Monika H. and Leroux, Ian D. and Vuleti{\'c}, Vladan},
  journal = {Phys. Rev. Lett.},
  volume = {104},
  pages = {073604},
  year = {2010},
  doi = {10.1103/physrevlett.104.073604}
}

@article{Schneeweiss2018,
  title = {Cold-atom-based implementation of the quantum {Rabi} model},
  author = {Schneeweiss, P. and Dareau, A. and Sayrin, C.},
  journal = {Phys. Rev. A},
  publisher = {American Physical Society},
  volume = {98},
  issue = {2},
  pages = {021801(R)},
  year = {2018},
  month = {Aug},
  url = {https://link.aps.org/doi/10.1103/PhysRevA.98.021801}
}

@article{Schulte2015,
  title = {Quadrature Squeezed Photons from a Two-Level System},
  author = {Schulte, Carsten H. H. and Hansom, Jack and Jones, Alex E. and Matthiesen, Clemens and Le Gall, Claire and Atat{\"u}re, Mete},
  journal = {Nature},
  volume = {525},
  pages = {222--225},
  year = {2015},
  doi = {10.1038/nature14868}
}

@book{Scully1997,
  title = {Quantum Optics},
  author = {Marlan O. Scully and M. Suhail Zubairy},
  publisher = {Cambridge University Press},
  year = {1997},
  doi = {10.1017/cbo9780511813993}
}

@article{Shah2025,
  title = {Dissipative phase transition in the two-photon {Dicke} model},
  author = {Shah, Aanal Jayesh and Kirton, Peter and Felicetti, Simone and Alaeian, Hadiseh},
  journal = {Phys. Rev. Lett.},
  volume = {135},
  number = {17},
  pages = {173602},
  year = {2025},
  doi = {10.1103/physrevlett.135.173602}
}

@misc{Solak2025,
  title = {Optical cavity as a directional quantum emitter},
  author = {Luiz O. R. Solak and Bruno L. Vermes and Antonio S. M. de Castro and Daniel Z. Rossatto and Celso J. Villas-Boas},
  year = {2025},
  eprint = {2505.09298},
  archiveprefix = {arXiv},
  primaryclass = {quant-ph},
  url = {https://arxiv.org/abs/2505.09298}
}

@article{Stitely2023,
  title = {Quantum Fluctuation Dynamics of Dispersive Superradiant Pulses in a Hybrid Light-Matter System},
  author = {Stitely, Kevin C. and Finger, Fabian and Rosa-Medina, Rodrigo and Ferri, Francesco and Donner, Tobias and Esslinger, Tilman and Parkins, Scott and Krauskopf, Bernd},
  journal = {Phys. Rev. Lett.},
  volume = {131},
  pages = {143604},
  year = {2023},
  doi = {10.1103/physrevlett.131.143604}
}

@article{Stolyarov2025,
  title = {Two-photon coupling via {Josephson} element: Breaking the symmetry with magnetic fields},
  author = {Stolyarov, E. V. and Andriichuk, V. L. and Sokolov, A. M.},
  journal = {Phys. Rev. B},
  publisher = {American Physical Society},
  volume = {111},
  issue = {21},
  pages = {214517},
  year = {2025},
  month = {Jun},
  doi = {10.1103/w12t-92qg}
}

@article{Tavis1968,
  title = {Exact Solution for an {N}-Molecule--Radiation-Field {Hamiltonian}},
  author = {Tavis, M. and Cummings, F. W.},
  journal = {Phys. Rev.},
  volume = {170},
  number = {2},
  pages = {379--384},
  year = {1968},
  doi = {10.1103/physrev.170.379}
}

@article{Tse2019,
  title = {Quantum-Enhanced Advanced {LIGO} Detectors in the Era of Gravitational-Wave Astronomy},
  author = {Tse, M. and others},
  journal = {Phys. Rev. Lett.},
  volume = {123},
  number = {23},
  pages = {231107},
  year = {2019},
  doi = {10.1103/physrevlett.123.231107}
}

@article{VillasBoas2019,
  title = {Multiphoton {Jaynes}-{Cummings} {Model}: {Arbitrary} {Rotations} in {Fock} {Space} and {Quantum} {Filters}},
  author = {Villas-Boas, Celso J. and Rossatto, Daniel Z.},
  journal = {Phys. Rev. Lett.},
  publisher = {American Physical Society},
  volume = {122},
  issue = {12},
  number = {12},
  pages = {123604},
  year = {2019},
  month = {mar},
  doi = {10.1103/physrevlett.122.123604}
}

@article{Vogel1989,
  title = {$k$-Photon {Jaynes--Cummings} Model with Coherent Atomic Preparation: Squeezing and Coherence},
  author = {Vogel, W. and Welsch, D.-G.},
  journal = {Phys. Rev. A},
  volume = {40},
  pages = {7113--7120},
  year = {1989},
  doi = {10.1103/physreva.40.7113}
}

@article{Walls1981,
  title = {Reduced Quantum Fluctuations in Resonance Fluorescence},
  author = {Walls, D. F. and Zoller, P.},
  journal = {Phys. Rev. Lett.},
  volume = {47},
  pages = {709--711},
  year = {1981},
  doi = {10.1103/physrevlett.47.709}
}

@article{Walls1983,
  title = {Squeezed States of Light},
  author = {Walls, D. F.},
  journal = {Nature},
  volume = {306},
  pages = {141--146},
  year = {1983},
  doi = {10.1038/306141a0}
}

@article{Wang2016,
  title = {Method for observing robust and tunable phonon blockade in a nanomechanical resonator coupled to a charge qubit},
  author = {Wang, Xin and Miranowicz, Adam and Li, Hong-Rong and Nori, Franco},
  journal = {Phys. Rev. A},
  volume = {93},
  number = {6},
  pages = {063861},
  year = {2016},
  month = {jun},
  doi = {10.1103/physreva.93.063861}
}

@article{Wang2020,
  title = {Supercorrelated Radiance in Nonlinear Photonic Waveguides},
  author = {Wang, Zhihai and Jaako, Tuomas and Kirton, Peter and Rabl, Peter},
  journal = {Phys. Rev. Lett.},
  volume = {124},
  issue = {21},
  pages = {213601},
  year = {2020},
  month = {May},
  publisher = {American Physical Society},
  doi = {10.1103/PhysRevLett.124.213601},
}

@article{Wang2021,
  title = {Nonequilibrium thermal transport and photon squeezing in a quadratic qubit-resonator system},
  author = {Wang, Chen and Chen, Hua and Liao, Jie-Qiao},
  journal = {Phys. Rev. A},
  publisher = {American Physical Society},
  volume = {104},
  issue = {3},
  pages = {033701},
  year = {2021},
  month = {Sep},
  url = {https://link.aps.org/doi/10.1103/PhysRevA.104.033701}
}

@article{Wang2026,
  title = {Large-scale array of squeezed light and synchronization using atomic vapor},
  author = {Wang, Lin and Zhang, Xichang and Manannikov, Konstantin and Davidson, Nir and Hu, Ying and Hao, Dongdong and Xiao, Yanhong},
  journal = {Light Sci. Appl.},
  publisher = {Nature Publishing Group UK, London},
  volume = {15},
  number = {1},
  pages = {365},
  year = {2026}
}

@article{Wineland1994,
  title = {Squeezed atomic states and projection noise in spectroscopy},
  author = {Wineland, D. J. and Bollinger, J. J. and Itano, W. M. and Moore, F. L. and Heinzen, D. J.},
  journal = {Phys. Rev. A},
  volume = {50},
  number = {1},
  pages = {67--88},
  year = {1994},
  doi = {10.1103/physreva.50.67}
}

@article{Ying2025,
  title = {Critical Quantum Metrology in a Stabilized Two-Photon {Rabi} Model},
  author = {Ying, Zu-Jian and Han, Hang-Hang and Li, Bo-Jian and Felicetti, Simone and Braak, Daniel},
  journal = {Adv. Quantum Technol.},
  publisher = {Wiley Online Library},
  pages = {e00263},
  year = {2025}
}

@article{Zhang2023,
  title = {Photon blockade in the {Jaynes-Cummings} model with two-photon dissipation},
  author = {Haoliang Zhang and Zhenglu Duan},
  journal = {Opt. Express},
  publisher = {Optica Publishing Group},
  volume = {31},
  number = {14},
  pages = {22580--22593},
  year = {2023},
  month = {Jul},
  doi = {10.1364/oe.492302}
}

@article{Zhang2025,
  title = {Unraveling Superradiance: Entanglement and Mutual Information in Collective Decay},
  author = {Zhang, Xin H. H. and Malz, Daniel and Rabl, Peter},
  journal = {Phys. Rev. Lett.},
  publisher = {American Physical Society (APS)},
  volume = {135},
  number = {3},
  year = {2025},
  month = {July},
  doi = {10.1103/qbfk-zrzc}
}

@article{Zhou2006,
  title = {Nonlinear {Coupling} of {Nanomechanical} {Resonators} to {Josephson} {Quantum} {Circuits}},
  author = {Zhou, Xingxiang and Mizel, Ari},
  journal = {Phys. Rev. Lett.},
  volume = {97},
  number = {26},
  pages = {267201},
  year = {2006},
  month = {dec},
  doi = {10.1103/physrevlett.97.267201}
}

@article{Zhou2025,
  title = {Universal Photon Blockade},
  author = {Zhou, Yan-Hui and Liu, Tong and Su, Qi-Ping and Zhang, Xing-Yuan and Wu, Qi-Cheng and Chen, Dong-Xu and Shi, Zhi-Cheng and Shen, H. Z. and Yang, Chui-Ping},
  journal = {Phys. Rev. Lett.},
  publisher = {American Physical Society},
  volume = {134},
  issue = {18},
  pages = {183601},
  year = {2025},
  month = {May},
  doi = {10.1103/physrevlett.134.183601}
}

@article{Zou2020,
  title = {Multiphoton blockade in the two-photon {Jaynes}-{Cummings} model},
  author = {Zou, Fen and Zhang, Xiao-Ya and Xu, Xun-Wei and Huang, Jin-Feng and Liao, Jie-Qiao},
  journal = {Phys. Rev. A},
  volume = {102},
  number = {5},
  pages = {053710},
  year = {2020},
  month = {nov},
  doi = {10.1103/physreva.102.053710}
}

@article{Kessler2012,
  title = {Generalized {Schrieffer-Wolff} formalism for dissipative systems},
  author = {Kessler, E. M.},
  journal = {Phys. Rev. A},
  volume = {86},
  issue = {1},
  pages = {012126},
  year = {2012},
  doi = {10.1103/PhysRevA.86.012126}
}

@article{Reiter2012,
  title = {Effective operator formalism for open quantum systems},
  author = {Reiter, Florentin and S{\o}rensen, Anders S.},
  journal = {Phys. Rev. A},
  volume = {85},
  issue = {3},
  pages = {032111},
  year = {2012},
  doi = {10.1103/PhysRevA.85.032111}
}

@article{Buca2012,
  title = {A note on symmetry reductions of the {Lindblad} equation: transport in constrained open spin chains},
  author = {Bu{\v c}a, Berislav and Prosen, Toma{\v z}},
  journal = {New J. Phys.},
  volume = {14},
  pages = {073007},
  year = {2012},
  doi = {10.1088/1367-2630/14/7/073007}
}

@article{Albert2014,
  title = {Symmetries and conserved quantities in {Lindblad} master equations},
  author = {Albert, Victor V. and Jiang, Liang},
  journal = {Phys. Rev. A},
  volume = {89},
  issue = {2},
  pages = {022118},
  year = {2014},
  doi = {10.1103/PhysRevA.89.022118}
}

@article{Koppenhofer2022,
  title = {Dissipative Superradiant Spin Amplifier for Enhanced Quantum Sensing},
  author = {Koppenh{\"o}fer, Martin and Groszkowski, Peter and Lau, Hoi-Kwan and Clerk, A. A.},
  journal = {PRX Quantum},
  volume = {3},
  issue = {3},
  pages = {030330},
  year = {2022},
  doi = {10.1103/PRXQuantum.3.030330}
}

@article{Koppenhofer2023,
  title = {Squeezed Superradiance Enables Robust Entanglement-Enhanced Metrology Even with Highly Imperfect Readout},
  author = {Koppenh{\"o}fer, Martin and Groszkowski, Peter and Clerk, A. A.},
  journal = {Phys. Rev. Lett.},
  volume = {131},
  issue = {6},
  pages = {060802},
  year = {2023},
  doi = {10.1103/PhysRevLett.131.060802}
}

@article{Belliardo2026,
  title = {Extracting information from a superradiant burst using simple measurements},
  author = {Belliardo, Federico and Chu, Anjun and Koppenh{\"o}fer, Martin and Clerk, Aashish A.},
  journal = {PRX Quantum},
  year = {2026},
  eprint = {2603.13130},
  archiveprefix = {arXiv},
  doi = {10.1103/1m4s-kky2}
}

@article{Lambert2026,
title = {QuTiP 5: The Quantum Toolbox in Python},
journal = {Physics Reports},
volume = {1153},
pages = {1-62},
year = {2026},
note = {QuTiP 5: The Quantum Toolbox in Python},
issn = {0370-1573},
doi = {https://doi.org/10.1016/j.physrep.2025.10.001},
author = {Neill Lambert and Eric Giguère and Paul Menczel and Boxi Li and Patrick Hopf and Gerardo Suárez and Marc Gali and Jake Lishman and Rushiraj Gadhvi and Rochisha Agarwal and Asier Galicia and Nathan Shammah and Paul Nation and J.R. Johansson and Shahnawaz Ahmed and Simon Cross and Alexander Pitchford and Franco Nori}
}

\clearpage
\newpage
\appendix
\section{Analytical formalism in the bad-cavity regime}
\label{app:analytical}

This appendix derives the analytical results used in the main text: the spin-only master equation, Eq.~\eqref{eq:spinME}, through a Schrieffer--Wolff elimination of the cavity photons; the one-photon variance, Eq.~\eqref{eq:vmin_1ph}, through a second-order cumulant expansion; and the two-photon variance, Eq.~\eqref{eq:vmin_2ph}, through a spin--cavity mean-field factorization that retains the cavity second moments.

The equations of motion for expectation values follow from Eq.~\eqref{eq:ME},
\begin{equation}
    \frac{d}{dt}\langle O\rangle
    =
    -i\langle[O,H_\alpha]\rangle
    +
    \kappa\langle\mathcal{D}^\dagger[a]O\rangle,
\label{eq:app_moment_evolution}
\end{equation}
with the adjoint dissipator
\begin{equation}
\mathcal{D}^\dagger[a]O
=
a^\dagger Oa-\frac12\{a^\dagger a,O\}.
\end{equation}
To analyze the generation of optical squeezing, we develop an approximate approach to access nontrivial properties of mean-field and Gaussian fluctuations of the cavity mode. Accordingly, for the one-photon model, we retain second-order
spin and spin--cavity correlations through a
second-order cumulant expansion. For the two-photon model, we can directly factorize 
spin--cavity moments while retaining the cavity second moments $\langle a^2\rangle$ and $\langle a^\dagger a\rangle$. 

In the bad-cavity regime, the cavity relaxes much faster than the collective spin evolves. We therefore adiabatically eliminate the cavity variables by setting the time derivatives of the cavity moments and the relevant mixed moments to zero while treating the spin moments as fixed.
The resulting steady-state cavity moments describe the cavity response after its initial relaxation, with their time dependence determined by the slowly-evolving spin.

\subsection{Effective spin-only master equation: Schrieffer-Wolf
transformation}
\label{app:spinME}
Here we derive the effective collective-spin master equation obtained by eliminating the lossy cavity to second order in the light--matter coupling. The Liouvillian super-operator of Eq.~\eqref{eq:ME} can be written as $\mathcal{L}=\mathcal{L}_0+\mathcal{L}_1$, with the cavity-only part $\mathcal{L}_0$ and the coupling $\mathcal{L}_1$ as
\begin{align}
    \mathcal{L}_0\rho
    &= -i\Delta_\alpha[a^\dagger a,\rho]
    +\kappa\mathcal{D}[a]\rho\,,
    \\
    \mathcal{L}_1\rho
    &= -ig_\alpha\left[a^\alpha\,J_+ + a^{\dagger^\alpha} J_-,\rho\right]\,.    
\label{eq:app_L_split}
\end{align}

In the weak-coupling bad-cavity regime, we assume that the
cavity remains close to its vacuum state and relaxes much
faster than the collective spin. A second-order Born--Markov elimination then yields an effective spin generator governed by the cavity vacuum correlation function~\cite{Kessler2012, Reiter2012}
\begin{equation}
    C_\alpha(\tau)
    =\left\langle a^\alpha(\tau)a^{\dagger\alpha}(0)\right\rangle_0.
\end{equation}
For a damped harmonic cavity in vacuum,
\begin{equation}
    C_\alpha(\tau)
    =\alpha!\exp\!\left[-\alpha
    \left(\frac{\kappa}{2}+i\Delta_\alpha\right)\tau\right].
\label{eq:app_cavity_correlation}
\end{equation}
Defining the complex coefficient
\begin{equation}
    K_\alpha=g_\alpha^2\int_0^\infty d\tau\,C_\alpha(\tau),
\end{equation}
we obtain
\begin{align}
    K_\alpha
    =\frac{\alpha!g_\alpha^2}
{\alpha(\kappa/2+i\Delta_\alpha)}
    =\frac{(\alpha-1)!g_\alpha^2}
    {\kappa/2+i\Delta_\alpha}.
\label{eq:app_effective_coefficient}
\end{align}
The real and imaginary parts determine the collective decay rate and coherent spin interaction, respectively
\begin{equation}
    \Gamma_\alpha=2\operatorname{Re}K_\alpha,
    \qquad
    \chi_\alpha=\operatorname{Im}K_\alpha.
\end{equation}
Since $(\alpha-1)!=1$ for both $\alpha=1$ and $\alpha=2$,
\begin{align}
    \Gamma_\alpha
    &=\frac{4g_\alpha^2\kappa}
    {\kappa^2+4\Delta_\alpha^2},\\
    \chi_\alpha
    &=-\frac{4g_\alpha^2\Delta_\alpha}
    {\kappa^2+4\Delta_\alpha^2}.
\end{align}
The resulting master equation for the spin-reduced density matrix $\rho_s$ reads
\begin{equation}
    {\frac{d\rho_s}{dt}
    =-i[\chi_\alpha J_+J_-,\rho_s]
    +\Gamma_\alpha\mathcal{D}[J_-]\rho_s.}
\label{eq:app_effective_spin_ME}
\end{equation}
The identical functional form of the coefficients for the one- and two-photon interactions follows from the cancellation between the factorial enhancement of the vacuum correlation function and the faster decay of higher-order cavity correlations. Their numerical values nevertheless differ because $g_1=g/\sqrt{N}$ and $g_2=g/N$.

This allows us to write a spin-only ME, and to the first order, it is what adiabatic elimination gives. From the formal behavior, we expect an effective spin decay channel as $\Gamma_\alpha \mathcal{D}[J_-] \rho_s(t)$ with a decay rate $\Gamma_\alpha$ coming from the photon-mediated dissipative interaction, i.e., collective decay. Therefore, formally, one-photon and two-photon coupling look the same from the collective spin point of view, and the photon difference is manifested in the relationship between spins as a source for photons. 

The distinction between the two interactions becomes apparent in the cavity response to the collective spin. To leading order in the bad-cavity expansion,
\begin{align}
    \langle a\rangle_{\mathrm{1-ph}}
    &\simeq
    -\frac{2ig_1}{\kappa+2i\Delta_1}
    \langle J_-\rangle,
    \\
    \langle a^2\rangle_{\mathrm{2-ph}}
    &\simeq
    -\frac{2ig_2}{\kappa+2i\Delta_2}
    \langle J_-\rangle.
\label{eq:effective_spin_cavity}
\end{align}
Thus, while both interactions produce collective spin relaxation, the spin coherence acts as a source for the single-photon field amplitude in the one-photon model and for the anomalous two-photon amplitude in the two-photon model. This distinction is particularly important for the generation of photonic squeezing, which depends on the cavity fluctuations rather
than solely on the effective spin dynamics.

\subsection{One-photon coupling}
\label{app:one_photon}
For $\alpha=1$, the exact cavity-moment equations obtained from Eq.~\eqref{eq:app_moment_evolution} are
\begin{align}
    \frac{d}{dt}\langle a\rangle
    &=
    -\left(\frac{\kappa}{2}+i\Delta_1\right)\langle a\rangle
    -ig_1\langle J_-\rangle,
    \label{eq:app_1ph_a}
    \\
    \frac{d}{dt}\langle a^\dagger a\rangle
    &=
    -\kappa\langle a^\dagger a\rangle
    +ig_1\left(
    \langle aJ_+\rangle-\langle a^\dagger J_-\rangle
    \right),
\label{eq:app_1ph_n}
\\
    \frac{d}{dt}\langle a^2\rangle
    &=
    -(\kappa+2i\Delta_1)\langle a^2\rangle
    -2ig_1\langle aJ_-\rangle\,.
\label{eq:app_1ph_a2}
\end{align}
The mixed emitter--cavity moments obey
\begin{align}
    \frac{d}{dt}\langle aJ_-\rangle
    &=
    -\left(\frac{\kappa}{2}+i\Delta_1\right)
    \langle aJ_-\rangle
    -ig_1\langle J_-^2\rangle \\ \nonumber
    &\quad +2ig_1\langle a^2J_z\rangle,
\\
    \frac{d}{dt}\langle aJ_+\rangle
    &=
    -\left(\frac{\kappa}{2}+i\Delta_1\right)
    \langle aJ_+\rangle
    -ig_1\langle J_+J_-\rangle \\ \nonumber
    & \quad -2ig_1\langle a^\dagger aJ_z\rangle,
\\
    \frac{d}{dt}\langle aJ_z\rangle
    &=
    -\left(\frac{\kappa}{2}+i\Delta_1\right)
    \langle aJ_z\rangle
    -ig_1\langle J_-J_z\rangle
\nonumber\\
    &\quad
    -ig_1\langle a^2J_+\rangle
    +ig_1\langle(a^\dagger a+1)J_-\rangle\,.
\label{eq:app_1ph_aJz}
\end{align}

\subsubsection{Second-order cumulant expansion}

The mixed-moment equations couple to third-order moments and do not close. We neglect connected third-order correlations~\cite{Kubo1962, Kira2008, SanchezBarquilla2020, FowlerWright2023}, approximating each third moment by its cumulant reconstruction
\begin{align}
    \langle ABC\rangle\simeq\mathcal{C}(A,B,C)
    & =
    \langle AB\rangle\langle C\rangle
    +\langle AC\rangle\langle B\rangle
    \nonumber\\
&+
    \langle A\rangle\langle BC\rangle
    -2\langle A\rangle\langle B\rangle\langle C\rangle.
\label{eq:app_cumulant_closure}
\end{align}
In particular,
\begin{align}
    \langle a^2J_z\rangle
    &\simeq
    \langle a^2\rangle\langle J_z\rangle
    +2\langle a\rangle\langle aJ_z\rangle
    -2\langle a\rangle^2\langle J_z\rangle,
\label{eq:app_1ph_cl_a2Jz}
\\
    \langle a^\dagger aJ_z\rangle
    &\simeq
    \langle a^\dagger a\rangle\langle J_z\rangle
    +\langle a^\dagger\rangle\langle aJ_z\rangle
    \nonumber\\
    &\quad
    +\langle a\rangle\langle a^\dagger J_z\rangle
    -2|\langle a\rangle|^2\langle J_z\rangle,
\\
    \langle a^2J_+\rangle
    &\simeq
    \langle a^2\rangle\langle J_+\rangle
    +2\langle a\rangle\langle aJ_+\rangle
    -2\langle a\rangle^2\langle J_+\rangle,
\\
    \langle(a^\dagger a+1)J_-\rangle
    &\simeq
    \left(\langle a^\dagger a\rangle+1\right)
    \langle J_-\rangle
    +\langle a^\dagger\rangle\langle aJ_-\rangle
\nonumber\\
    &\quad
    +\langle a\rangle\langle a^\dagger J_-\rangle
    -2|\langle a\rangle|^2\langle J_-\rangle.
\label{eq:app_1ph_cavity_closures}
\end{align}
These closures retain all spin and mixed spin--cavity second moments; only connected three-operator correlations are discarded.

\subsubsection{Adiabatic cavity moments}
We eliminate the cavity by setting the time derivatives in Eqs.~\eqref{eq:app_1ph_a}--\eqref{eq:app_1ph_aJz} and their conjugates to zero at fixed spin moments. Equation~\eqref{eq:app_1ph_a} gives the slaved amplitude; substituting the closures, Eqs.~\eqref{eq:app_1ph_cl_a2Jz}--\eqref{eq:app_1ph_cavity_closures}, into the remaining equations yields a linear algebraic system for the cavity and mixed moments in terms of spin moments. On resonance, $\Delta_1=0$, expanding its solution in $\kappa^{-1}$ gives
\begin{align}
    \langle a^\dagger a\rangle
    &=
    \frac{4g_1^2}{\kappa^2}\langle J_+J_-\rangle
    +\frac{32g_1^4}{\kappa^4}N^{(4)}
    +\mathcal{O}(\kappa^{-6}),
\label{eq:app_1ph_n_leading}
\\
    \langle a^2\rangle
    &=
    -\frac{4g_1^2}{\kappa^2}\langle J_-^2\rangle
    +\frac{32g_1^4}{\kappa^4}M^{(4)}
    +\mathcal{O}(\kappa^{-6}),
\label{eq:app_1ph_a2_leading}
\end{align}
where
\begin{align}
    N^{(4)}
    &=
    \langle J_-J_z\rangle\langle J_+\rangle
    +\langle J_+J_-\rangle\langle J_z\rangle
\nonumber\\
    &\quad
    +\langle J_-\rangle\langle J_+J_z\rangle
    -\langle J_-\rangle\langle J_+\rangle
    \left(1+2\langle J_z\rangle\right),
\label{eq:app_1ph_N4}
\\
    M^{(4)}
    &=
    -2\langle J_-\rangle\langle J_-J_z\rangle
    -\langle J_-^2\rangle\langle J_z\rangle
    +2\langle J_-\rangle^2
    \left(1+\langle J_z\rangle\right).
\label{eq:app_1ph_M4}
\end{align}
For the numerical comparisons in the main text, we use the unexpanded adiabatic solutions of the second-order cumulant system, thereby retaining all orders in $\kappa^{-1}$ consistent with the closure.

\subsubsection{Spin dynamics}
The first-order spin moments obey
\begin{align}
    \frac{d}{dt}\langle J_-\rangle
    &=2ig_1\langle aJ_z\rangle,
\\
    \frac{d}{dt}\langle J_+\rangle
    &=-2ig_1\langle a^\dagger J_z\rangle,
\\
    \frac{d}{dt}\langle J_z\rangle
    &=-ig_1\left(
    \langle aJ_+\rangle-\langle a^\dagger J_-\rangle
    \right),
\label{eq:app_1ph_spin_first}
\end{align}
and the required second moments, with third moments replaced through Eq.~\eqref{eq:app_cumulant_closure}, satisfy
\begin{align}
    \frac{d}{dt}\langle J_-^2\rangle
    &\simeq
    4ig_1\mathcal{C}(a,J_-,J_z)
    -2ig_1\langle aJ_-\rangle,
\\
    \frac{d}{dt}\langle J_+^2\rangle
    &\simeq
    -4ig_1\mathcal{C}(a^\dagger,J_+,J_z)
    -2ig_1\langle a^\dagger J_+\rangle,
\\
    \frac{d}{dt}\langle J_+J_-\rangle
    &\simeq
    2ig_1\mathcal{C}(a,J_+,J_z)
    -2ig_1\mathcal{C}(a^\dagger,J_z,J_-),
\\
    \frac{d}{dt}\langle J_-J_z\rangle
    &\simeq
    2ig_1\mathcal{C}(a,J_z,J_z)
    -ig_1\mathcal{C}(a,J_-,J_+)
\nonumber\\
    &\quad
    +ig_1\mathcal{C}(a^\dagger,J_-,J_-),
\\
    \frac{d}{dt}\langle J_+J_z\rangle
    &\simeq
    -2ig_1\mathcal{C}(a^\dagger,J_z,J_z)
    -ig_1\mathcal{C}(a,J_+,J_+)
\nonumber\\
    &\quad
    +ig_1\mathcal{C}(a^\dagger,J_+,J_-),
\\
    \frac{d}{dt}\langle J_z^2\rangle
    &\simeq
    -ig_1\Big[
    2\mathcal{C}(a,J_+,J_z)
    +\langle aJ_+\rangle
\nonumber\\
    &\qquad
    -2\mathcal{C}(a^\dagger,J_-,J_z)
    +\langle a^\dagger J_-\rangle
    \Big].
\label{eq:app_1ph_spin_second}
\end{align}
Pair moments with the opposite operator order follow from
\begin{align}
    \langle J_-J_+\rangle
    &=
    \langle J_+J_-\rangle-2\langle J_z\rangle,
\\
    \langle J_zJ_-\rangle
    &=
    \langle J_-J_z\rangle-\langle J_-\rangle,
    \qquad
    \langle J_zJ_+\rangle
    =
    \langle J_+J_z\rangle+\langle J_+\rangle\,.
\end{align}
Substituting the adiabatic cavity and mixed moments into Eqs.~\eqref{eq:app_1ph_spin_first}--\eqref{eq:app_1ph_spin_second} closes the dynamics on the spin vector
\begin{align}
    \mathbf{y}=\big(&
    \langle J_-\rangle,\langle J_+\rangle,\langle J_z\rangle,
    \langle J_-^2\rangle,\langle J_+^2\rangle,
\nonumber\\
    &
    \langle J_+J_-\rangle,\langle J_-J_z\rangle,
    \langle J_+J_z\rangle,\langle J_z^2\rangle
    \big)^{\mathsf T},
\end{align}
which we integrate numerically, reconstructing the cavity observables algebraically at each time. For the initial state of Eq.~\eqref{eq:initial_state}, the required moments are
\begin{equation}
\begin{aligned}
    \langle J_\pm\rangle_0 &= \frac{N}{2},
    & \langle J_z\rangle_0 &= 0,
\\
    \langle J_\pm^2\rangle_0 &= \frac{N(N-1)}{4},
    & \langle J_z^2\rangle_0 &= \frac{N}{4},
\\
    \langle J_+J_-\rangle_0 &= \frac{N(N+1)}{4},
&
    \langle J_\pm J_z\rangle_0 &= \mp\frac{N}{4}.
\end{aligned}
\label{eq:app_1ph_initial_moments}
\end{equation}
The ordered moments $\langle J_\pm J_z\rangle_0$ are nonzero and must be retained even though $\langle J_z\rangle_0=0$.

\subsubsection{Cavity-mode squeezing}
Minimizing the variance of Eq.~\eqref{eq:varX} over $\phi$ gives $\phi_{\min}=[\arg(\langle a^2\rangle-\langle a\rangle^2)+\pi]/2$ (modulo $\pi$) and
\begin{equation}
    V_{\min}^{(1)}(t)
    =
    \langle a^\dagger a\rangle-|\langle a\rangle|^2
    -
    \left|\langle a^2\rangle-\langle a\rangle^2\right|.
\label{eq:app_1ph_variance_moments}
\end{equation}
Substituting Eqs.~\eqref{eq:app_1ph_n_leading}--\eqref{eq:app_1ph_a2_leading} yields Eq.~\eqref{eq:vmin_1ph}: the displaced amplitude cancels exactly, and the leading contribution is controlled by the connected correlators. For the initial $+x$-polarized state, $\langle J_+J_-\rangle_{c,0}=N/4$ and $\langle J_-^2\rangle_{c,0}=-N/4$, so the two contributions cancel at order $\kappa^{-2}$.

\subsubsection{Relation to spin squeezing}
\label{appendix_spin_squeezing}
The physical content of Eq.~(\ref{eq:vmin_1ph}) becomes explicit when the connected
correlators are expressed through the transverse spin fluctuations. Writing
$\delta J_\mu = J_\mu - \langle J_\mu\rangle$ and using $[J_x,J_y]=iJ_z$, one finds
\begin{align}
\langle J_+J_-\rangle_c &= \mathrm{Var}(J_x)+\mathrm{Var}(J_y)+\langle J_z\rangle, \\
\langle J_-^2\rangle_c &= \mathrm{Var}(J_x)-\mathrm{Var}(J_y)-2i\,C_{xy},
\end{align}
with $C_{xy}=\tfrac12\langle\{\delta J_x,\delta J_y\}\rangle$. 

The combination
$\mathrm{Var}(J_x)+\mathrm{Var}(J_y)-|\langle J_-^2\rangle_c|$ is twice the smallest
eigenvalue of the transverse covariance matrix, i.e.\ $2\min_\varphi\mathrm{Var}(J_\varphi)$
with $J_\varphi=\cos\varphi\,J_x+\sin\varphi\,J_y$. Equation~(\ref{eq:vmin_1ph}) then reads
\begin{equation}
V^{(1)}_{\min}(t)=\left(\frac{2g_1}{\kappa}\right)^{2}
\Big[\,2\min_\varphi\mathrm{Var}(J_\varphi)+\langle J_z\rangle\Big]
+\mathcal{O}(\kappa^{-4}),
\end{equation}
so that the cavity field is quadrature-squeezed if and only if
\begin{equation}
\min_\varphi\mathrm{Var}(J_\varphi)<-\frac{\langle J_z\rangle}{2}.
\label{eq:dipole_sq}
\end{equation}
By the uncertainty relation
$\mathrm{Var}(J_\varphi)\,\mathrm{Var}(J_{\varphi+\pi/2})\geq\langle J_z\rangle^2/4$,
the right-hand side is the transverse noise of a minimum-uncertainty state with
isotropic fluctuations, and Eq.~(\ref{eq:dipole_sq}) is the condition for squeezing
of the collective dipole~\cite{Walls1981}. When the mean spin points along $-z$, it
coincides with the Kitagawa--Ueda criterion~\cite{Kitagawa1993}. Two consequences
follow. First, one-photon squeezing requires $\langle J_z\rangle<0$: in the upper
hemisphere Eq.~(\ref{eq:dipole_sq}) cannot be satisfied. Second, for a coherent spin
state tilted by $\theta$, $\min_\varphi\mathrm{Var}(J_\varphi)=(N/4)\cos^2\theta$ and
$\langle J_z\rangle=(N/2)\cos\theta$, which reproduces Eq.~(\ref{eq:theta_1ph}); at
$\theta=\pi/2$ both sides of Eq.~(\ref{eq:dipole_sq}) vanish. Thus, at leading order in the bad-cavity expansion, the slaved field $a\simeq-(2ig_1/\kappa)J_-$ maps the
quadrature noise of the collective dipole onto the light, and one-photon field squeezing is a direct witness of collective dipole squeezing generated during the decay.

\subsection{Two-photon interaction}
\label{app:two_photon}
For $\alpha=2$, the exact mixed cavity-moment equations are
\begin{align}
    \frac{d}{dt}\langle a\rangle
    &=
    -\left(\frac{\kappa}{2}+i\Delta_2\right)\langle a\rangle
    -2ig_2\langle a^\dagger J_-\rangle,
\label{eq:app_2ph_a_exact}
\\
    \frac{d}{dt}\langle a^\dagger a\rangle
    &=
    -\kappa\langle a^\dagger a\rangle
    +2ig_2\left(
    \langle a^2J_+\rangle-\langle a^{\dagger2}J_-\rangle
    \right),
\label{eq:app_2ph_n_exact}
\\
    \frac{d}{dt}\langle a^2\rangle
    &=
    -(\kappa+2i\Delta_2)\langle a^2\rangle
    -2ig_2\langle(2a^\dagger a+1)J_-\rangle\,.
\label{eq:app_2ph_a2_exact}
\end{align}

\subsubsection{Spin--cavity mean-field approximation}
We factorize mixed spin--cavity moments,
$\langle O_{\mathrm{cav}}O_{\mathrm{spin}}\rangle
\simeq
\langle O_{\mathrm{cav}}\rangle\langle O_{\mathrm{spin}}\rangle$,
while retaining $\langle a^2\rangle$ and $\langle a^\dagger a\rangle$ as dynamical variables
\begin{align}
    \frac{d}{dt}\langle a^\dagger a\rangle
    &=
    -\kappa\langle a^\dagger a\rangle
    +2ig_2\left(
    \langle a^2\rangle\langle J_+\rangle
    -\langle a^{\dagger2}\rangle\langle J_-\rangle
    \right),
\label{eq:app_2ph_n}
\\
    \frac{d}{dt}\langle a^2\rangle
    &=
    -(\kappa+2i\Delta_2)\langle a^2\rangle
    -2ig_2\left(2\langle a^\dagger a\rangle+1\right)
    \langle J_-\rangle\,.
\label{eq:app_2ph_a2}
\end{align}
The parity symmetry of Sec.~\ref{sec:symmetry} enforces $\langle a\rangle=0$ throughout, while the vacuum term in Eq.~\eqref{eq:app_2ph_a2} drives $\langle a^2\rangle$, which feeds the photon number through Eq.~\eqref{eq:app_2ph_n}: the mean coherence acts as a parametric pump.

\subsubsection{Adiabatic cavity moments}

Setting the time derivative in Eq.~\eqref{eq:app_2ph_a2} to zero at fixed spin moments gives
\begin{equation}
    \langle a^2\rangle
    =-\frac{2ig_2\big(2\langle a^\dagger a\rangle+1\big)}{\kappa+2i\Delta_2}\,
    \langle J_-\rangle\,,
\label{eq:app_2ph_a2_intermediate}
\end{equation}
and substituting this into the stationary form of Eq.~\eqref{eq:app_2ph_n} yields
$\langle a^\dagger a\rangle\big(\kappa^2+4\Delta_2^2\big)
=8g_2^2|\langle J_-\rangle|^2\big(2\langle a^\dagger a\rangle+1\big)$,
so that $2\langle a^\dagger a\rangle+1=(\kappa^2+4\Delta_2^2)/D$ with
$D\equiv\kappa^2+4\Delta_2^2-16g_2^2|\langle J_-\rangle|^2$. The closed solutions are
\begin{align}
    \langle a^2\rangle
    &\simeq
    -\frac{
    2g_2\langle J_-\rangle(2\Delta_2+i\kappa)
    }{
    \kappa^2+4\Delta_2^2
    -16g_2^2|\langle J_-\rangle|^2
    },
\label{eq:a2_sol}
\\
    \langle a^\dagger a\rangle
    &\simeq
    \frac{
    8g_2^2|\langle J_-\rangle|^2
    }{
    \kappa^2+4\Delta_2^2
    -16g_2^2|\langle J_-\rangle|^2
    },
\label{eq:n_sol}
\end{align}
with $\langle a^{\dagger2}\rangle=\langle a^2\rangle^*$ and $\langle J_+\rangle=\langle J_-\rangle^*$. Both expressions are organized by the single detuned pump parameter
\begin{equation}
    \eta_\Delta
    \equiv
    \frac{4g_2|\langle J_-\rangle|}{\sqrt{\kappa^2+4\Delta_2^2}}\,.
\label{eq:app_eta_detuned}
\end{equation}

\subsubsection{Spin dynamics}
Applying the same factorization to the exact spin equations,
$d\langle J_-\rangle/dt=2ig_2\langle a^2J_z\rangle$ and
$d\langle J_z\rangle/dt=-ig_2(\langle a^2J_+\rangle-\langle a^{\dagger2}J_-\rangle)$,
and substituting Eq.~\eqref{eq:a2_sol} yields the closed mean-field flow
\begin{align}
    \frac{d}{dt}\langle J_-\rangle
    &=
    \frac{
    4g_2^2(\kappa-2i\Delta_2)
    \langle J_-\rangle\langle J_z\rangle
    }{
    \kappa^2+4\Delta_2^2
    -16g_2^2|\langle J_-\rangle|^2
    },
\label{eq:app_2ph_Jm_closed}
\\
    \frac{d}{dt}\langle J_z\rangle
    &=
    -\frac{
    4g_2^2\kappa|\langle J_-\rangle|^2
    }{
    \kappa^2+4\Delta_2^2
    -16g_2^2|\langle J_-\rangle|^2
    }.
\label{eq:app_2ph_Jz_closed}
\end{align}
The flow conserves the mean spin length, $|\langle J_-\rangle|^2+\langle J_z\rangle^2=N^2/4$ for the preparation of Eq.~\eqref{eq:initial_state}, which makes Eq.~\eqref{eq:app_2ph_Jz_closed} separable. 

\subsubsection{Cavity-mode squeezing}

Since $\langle a\rangle=0$, minimizing
Eq.~\eqref{eq:varX} over $\phi$
and subtracting the vacuum variance gives
\begin{equation}
    V_{\min}^{(2)}(t) =
    \langle a^\dagger a\rangle
    -|\langle a^2\rangle|.
\label{eq:app_2ph_variance_moments}
\end{equation}
Substituting Eqs.~\eqref{eq:a2_sol}
and \eqref{eq:n_sol} yields
\begin{equation}
    V_{\min}^{(2)}(t)
    \simeq
    -\frac{
    2g_2|\langle J_-\rangle|
\left(
    \sqrt{\kappa^2+4\Delta_2^2}
    -4g_2|\langle J_-\rangle|
    \right)
    }{
    \kappa^2+4\Delta_2^2
    -16g_2^2|\langle J_-\rangle|^2
    }.
\label{eq:app_2ph_variance_detuned}
\end{equation}
On resonance, $\Delta_2=0$, expanding this result
in $\kappa^{-1}$ leading order gives
\begin{equation}
    V_{\min}^{(2)}(t) =
    -\frac{2g_2|\langle J_-\rangle|}{\kappa}
    +\mathcal{O}(\kappa^{-2}).
\label{eq:app_2ph_variance_leading}
\end{equation}
The leading squeezing contribution depends directly
on the mean transverse spin coherence
$|\langle J_-\rangle|$ and appears at order
$\kappa^{-1}$.
It is therefore captured within the spin--cavity
mean-field approximation, unlike the
$\kappa^{-2}$ contribution involving connected
spin correlators in the one-photon model.
\end{document}